\documentclass[aps,prb,preprint,groupedaddress,amsmath,amssymb,nofootinbib,nobibnotes,notitlepage,floatfix]{revtex4-2}

\usepackage{bm}
\usepackage{graphicx}
\usepackage{amsmath}
\usepackage{amssymb}
\usepackage{mathtools}
\usepackage{xcolor}
\usepackage{array}
\usepackage{multirow}
\usepackage{comment}
\usepackage{tikz}
\usetikzlibrary{decorations.pathmorphing,decorations.markings,arrows.meta,
  positioning,fit,shapes.geometric,backgrounds}
\tikzset{
  fermionline/.style={draw, thick, postaction={decorate},
    decoration={markings, mark=at position 0.55 with {\arrow{Latex[length=1.6mm]}}}},
  coulombline/.style={decorate, thick,
    decoration={snake, amplitude=0.6pt, segment length=4pt}},
  procnode/.style={draw, rounded corners, align=center, font=\footnotesize,
    inner sep=3.5pt, minimum height=7.5mm, fill=blue!5},
  ionode/.style={draw, align=center, font=\footnotesize, inner sep=3.5pt,
    minimum height=7.5mm, fill=gray!8},
  flowarr/.style={-{Latex[length=2mm]}, thick},
}

\newcommand{\rperp}{\mathbf{r}_\perp}
\newcommand{\rperpp}{\mathbf{r}'_\perp}
\newcommand{\gradperp}{\nabla_\perp}
\newcommand{\eps}{\bm{\varepsilon}}
\newcommand{\epsinv}{\bm{\varepsilon}^{-1}}
\newcommand{\chio}{\bm{\chi}^{0}}
\newcommand{\mA}{\mathbf{A}}
\newcommand{\mM}{\mathbf{M}}
\newcommand{\mV}{\mathbf{V}}
\newcommand{\mX}{\mathbf{X}}
\newcommand{\mB}{\mathbf{B}}
\newcommand{\mS}{\mathbf{S}}
\newcommand{\mU}{\mathbf{U}}
\newcommand{\mW}{\mathbf{W}}
\newcommand{\mY}{\mathbf{Y}}
\newcommand{\mC}{\mathbf{C}}
\newcommand{\mD}{\mathbf{D}}
\newcommand{\mI}{\mathbf{I}}
\newcommand{\vv}{\mathbf{v}}
\newcommand{\vb}{\mathbf{b}}
\newcommand{\rc}{\mathbf{r}_{c}}
\newcommand{\vphi}{\bm{\phi}}
\newcommand{\bLam}{\bm{\Lambda}}
\newcommand{\Order}{\mathcal{O}}

\newcommand{\benchPairs}{3887}
\newcommand{\benchModes}{100}
\newcommand{\benchSubbandsMin}{12}
\newcommand{\benchSubbandsMax}{96}

\IfFileExists{convergence_defs.tex}{
\newcommand{\convMmax}{2436}
\newcommand{\convSubbands}{150}
\newcommand{\convPairs}{8100}

}{%
  \newcommand{\convMmax}{128}%
  \newcommand{\convSubbands}{150}\newcommand{\convPairs}{8100}%
  }

\begin{document}

\title{Large-Scale Acceleration of Structure-Aware Coulomb Kernels and Lindhard
       Screening for Gate-All-Around Transistors}

\author{Krishnendu Ghosh}
\email[Email: ]{krishnendu.ghosh@intel.com}
\author{Borna Obradovic}
\email[Email: ]{borna.obradovic@intel.com}
\affiliation{Computational and Modeling Technology, Intel Foundry,
             Hillsboro, Oregon 97124, USA}

\date{\today}

\begin{abstract}
The structure-aware Coulomb kernel is a central object in modeling electronic response of semiconducting nanowires. It sets the
random-phase-approximation (RPA) dielectric response and the screened
matrix elements from various perturbative sources of scattering.
In a realistic device such as a modern gate-all-around (GAA) transistor, the kernel must embed the gate stack and dielectric
heterogeneity. It must also account for the confinement geometry. The conventional route to build the kernel involves solving a
transverse 2D (Fourier transformed along longitudinal wire axis) Poisson problem once per longitudinal
wavevector $q$ and projecting the response onto a subband-pair basis. The
resulting per-$q$ build of potential response for each subband pair density and the following projection back onto the subband pairs are computationally intensive and often become a compute bottleneck in many application problems as the needed subband pair basis size ($N_p$) grows. We present a formalism that circumvents the issue
by exploiting spectral methods through splitting the transverse Poisson operator
into a $q$-independent flux matrix and a diagonal $q^{2}$ reaction term. A
single generalized eigendecomposition yields a closed modal form
of the projected Coulomb kernel, $\mV(q)=\mD\,\bm{\Lambda}(q)\,\mC$.
Here $q$ enters only through the diagonal entries $[\bm{\Lambda}(q)]_{\nu\nu}=1/(\lambda_\nu+q^{2})$.
The $\lambda_\nu$ are the generalized eigenvalues. The
same $\mC$ and $\mD$ projectors make the Lindhard dielectric matrix low-rank and the screened matrix elements follow from a
Sherman-Morrison-Woodbury identity involving a much smaller $m\times m$ matrix
($m\ll N_p$ retained modes) system. We derive the method and
establish its exactness in the complete-basis limit together with a controllable
truncation error. We benchmark its accuracy and performance
against the conventional route. We also demonstrate the efficacy of the proposed methodology by using it in a prototype technology modeling application.
\end{abstract}

\maketitle

\section{Introduction}
\label{sec:intro}
The electron-electron Coulomb interaction in semiconducting nanowires, shaped by the geometry and
dielectric environment, underlies a broad set of quantities that
determine the behavior of aggressively scaled transistors~\cite{Cui2003NanowireFET}. In a GAA nanowire field-effect transistor the carriers are confined to a
cross-section of a few nanometers~\cite{Agrawal2024RibbonFET} and are surrounded by gate
dielectrics and a metal gate. The response of charge density to a perturbation therefore differs substantially from its bulk or
strictly low-dimensional (infinite sheet like) idealizations. A quantitatively correct model
requires a structure-aware Coulomb kernel which embodies the pair-space matrix elements
$V_{p,p'}(q)$. These encode how a charge distribution of one subband pair
$p'=(i',j')$ produces an electrostatic potential seen by another pair $p=(i,j)$.
The gate stack, dielectric mismatch, and confinement boundary conditions
are built in. Multisubband RPA screening has previously been incorporated into gated silicon-nanowire mobility calculations,
including gate and dielectric-mismatch effects~\cite{Jin2007Screening}.
The influence of the surrounding dielectric environment on screening and charged-impurity scattering has also been studied
in quasi-one-dimensional systems~\cite{Konar2011Dielectric}.
These works establish the physical importance of the device environment by treating specific model structures.
We seek to address the associated computational problem for generic device cross-sections.

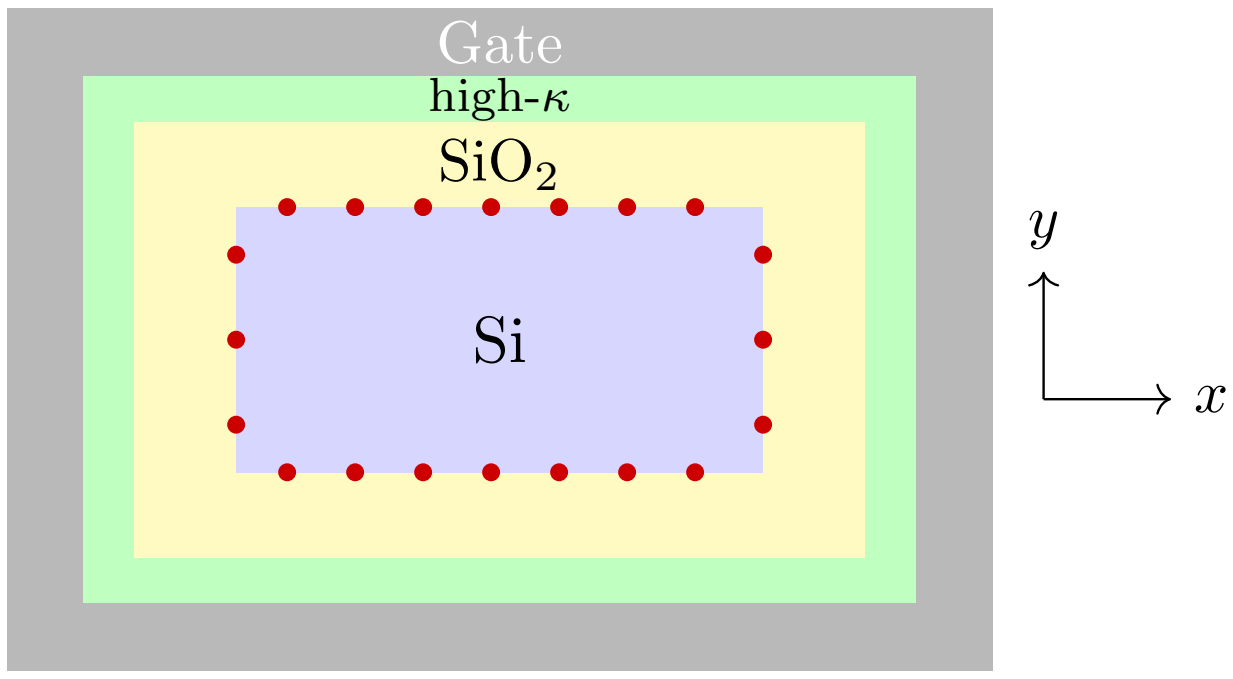
\begin{figure}[!htbp]
  \centering
  \begin{minipage}[c]{0.50\linewidth}
    \centering
    \resizebox{\linewidth}{!}{%
    \begin{tikzpicture}[scale=1.0]
      \fill[gray!55] (-2.9,-1.95) rectangle (2.9,1.95);
      \fill[green!25] (-2.45,-1.55) rectangle (2.45,1.55);
      \fill[yellow!30] (-2.15,-1.28) rectangle (2.15,1.28);
      \fill[blue!16] (-1.55,-0.78) rectangle (1.55,0.78);
      \foreach \x in {-1.25,-0.85,...,1.25}{
        \fill[red!80!black] (\x,0.78) circle (1.5pt);
        \fill[red!80!black] (\x,-0.78) circle (1.5pt);
      }
      \foreach \y in {-0.5,0,0.5}{
        \fill[red!80!black] (-1.55,\y) circle (1.5pt);
        \fill[red!80!black] (1.55,\y) circle (1.5pt);
      }
      \node at (0,0) {Si};
      \node at (0,1.03) {\footnotesize SiO$_2$};
      \node at (0,1.415) {\scriptsize high-$\kappa$};
      \node[white] at (0,1.75) {\footnotesize Gate};
      \draw[->] (3.2,-0.35) -- (3.95,-0.35)
        node[right, font=\footnotesize] {$x$};
      \draw[->] (3.2,-0.35) -- (3.2,0.4)
        node[above, font=\footnotesize] {$y$};
    \end{tikzpicture}}
  \end{minipage}
  \caption{\label{fig:ribbon}%
    Schematic of a transverse slice of a gated nanoribbon. A Si
    channel wrapped by an SiO$_2$ interfacial layer and a high-$\kappa$
    dielectric, enclosed by the gate electrode. Interface charge centers
    (dots) at the Si/SiO$_2$ interface scatter the carriers. Transport is
    along the ribbon normal to the slice.}
\end{figure}

Figure~\ref{fig:ribbon} shows the idealized
transverse slice used to model such a ribbon. In this geometry the confined
carrier wavefunctions, the dielectric layers of contrasting permittivity, and
the gate electrode all lie within a few nanometers of one another.
Charged interface states sitting at the Si/dielectric interface and random dopant fluctuations can not only affect mobility but also device-to-device
variability~\cite{Sudarsanan2021InterfaceTraps,Yoon2015DopantVariability}.
The full cross-section and the image charges in the gate and dielectrics shape
both the defect field and its screening by the carriers.
Neither a bulk nor an infinite-sheet screening model captures this, so the
screening must be computed in a structure-aware manner. GAA channels
are designed with ever-changing cross-sections, widths, and gate stacks.
Wider ribbons also occupy many subbands. Such structure-aware screening therefore has to be
evaluated repeatedly and at scale in technology modeling.

Together with the non-interacting polarizability $\chio$, the bare kernel
$\mV$ gives the dielectric matrix $\eps=\mI-\mV\chio$ and its inverse. This forms the crux of the random-phase approximation (RPA)~\cite{Lindhard1954,Pines1966,Mahan2000} which has applications in studying a plethora of condensed matter physical phenomena. In a multi-subband nanowire $\eps$ is a full matrix in the pair basis, so
screening mixes subband-subband interactions rather than scaling them. The screened
interaction, $\mW=\epsinv\mV$, then sets the matrix elements for scattering mechanisms that limit mobility~\cite{AndoFowlerStern1982,FischettiLaux1988,Boiko1991Transport,Boiko1991Dielectric,Jin2008Boltzmann} as well as
modulate the shape of the distribution function and hence high-field transport~\cite{FischettiLaux1988,Ferry2009}.
The zeros of $\det\eps$ locate plasmons and intersubband collective
modes~\cite{Pines1966,Mahan2000}. In a $GW$-type treatment the electron
self-energy is built from the same $\mW$, so band-edge
shifts and apparent band-gap narrowing follow from it~\cite{Hedin1965,Mahan2000}. In the static long-wavelength limit the charge density response derived from $\chio$ ties to quantum capacitance and determines self-consistent device electrostatics~\cite{Datta2005}.

Because all of these quantities are downstream of the structure-aware
$V_{p,p'}(q)$ and the associated dielectric response, the cost of computing those objects can set
the cost of the whole analysis in many cases.
Conventionally, the projected Coulomb kernel can be constructed by solving the Fourier-transformed transverse Poisson problem (referred to as P2DF1D hereafter)
separately for every pair-density source and projecting each resulting potential onto all observation pair densities. An equivalent alternative to this source-by-source P2DF1D construction is to construct the transverse Green's function first and evaluate the kernel through double spatial projections,
as demonstrated for cylindrically symmetric gated nanowires using an analytical radial Green's function~\cite{Jin2007Screening}.
The modal formulation developed here introduces a separable representation of the same Green function
as it replaces both source-by-source solves and full two-point storage by reusable projectors and diagonal $q$-dependent modal weights.
Therefore, by construction, it reduces the computational cost of evaluating the Coulomb kernel for many pair-density sources compared to both routes mentioned above, although the speedups reported here are measured against the
pair-source back-solve implementation. The reason for such choice is discussed further in Sec.~\ref{sec:coulomb}. Our direct implementation also forms
the $N_p\times N_p$ dielectric matrix at every $(q,\omega)$ grid point.
With $N_s$ subbands there are up to $N_s^2$ possible pairs.
Such screening calculations can dominate the overall simulation cost.
For example, Jin et al. report that solving the $q$-dependent
$10^4\times10^4$ matrix equation for 100 subbands was the most time-consuming
part of their simulation~\cite{Jin2007Screening}.

A potential way out of this expensive computation is to represent the solution of the P2DF1D problem in the eigenbasis of its own spatial operator which essentially is the idea
underlying spectral and eigenfunction-expansion methods for solving PDEs. The solution is represented by a subset of global modes and for smooth problems this converges exponentially in the number of retained
modes~\cite{GottliebOrszag1977,Boyd2001,CanutoHussainiQuarteroniZang2006,Trefethen2000}.
The key advantage in the present context is not the spectral accuracy per se but rather the
parametric reuse once the operator has been diagonalized. An entire family
of screening kernel responses to subband-pair sources, one for every longitudinal wavevector $q$, is obtained by algebra on the modal coefficients rather than
by repeated solves. The Fourier image of
$-\partial_z^{2}$ ($z$ being the longitudinal wire axis) is a rigid, diagonal shift $q^{2}$ of the transverse operator.
A shifted family of operators that share a common metric therefore shares a
single generalized eigenbasis. The per-$q$ Poisson solves for pair-density sources therefore collapse onto one eigendecomposition of the unshifted operator
followed by a diagonal rescaling $1/(\lambda_\nu+q^{2})$ per mode $\nu$.
Here $\lambda_\nu$ represents the eigenvalues of the unshifted operator.
Shift-invariant Krylov methods likewise reuse information across shifted
systems~\cite{Baumann2015Shifted}. The setup-and-reuse strategy is also practiced in
offline--online reduced-basis methods for parameterized
PDEs~\cite{Quarteroni2016ReducedBasis,Haasdonk2017ReducedBasis}.
However, in this work, the reusable basis follows from the shifted operator's generalized
eigenproblem rather than from snapshot selection.

A complementary scenario arises in the treatment of the dielectric inversion that follows Coulomb kernel build. When a matrix differs from an easily invertible one by a correction of low rank, its
inverse needs never be formed explicitly. The Sherman-Morrison-Woodbury identity
reduces the update to the solution of a small system whose dimension
equals the rank of the correction~\cite{Hager1989,GolubVanLoan2013}.
As we show in this work, the same modal projectors that diagonalize the transverse Poisson
operator turn the multi-subband dielectric $\eps=\mI-\mV\chio$ into a rank-$m$
update of the identity. The screened matrix elements therefore follow from a Woodbury
solve on an $m\times m$ system without needing the dense $N_p\times N_p$ inverse.

Although $GW$ calculations yield highly accurate quasiparticle energies, their application to large systems is challenging because of the cost of computing the inverse dielectric matrix, which has prompted the use of machine-learned approaches~\cite{Zauchner2023Dielectric}. On the other hand, reduced representations of dielectric response and screened interactions have played an important role in extending many-body perturbation calculations to large systems. Govoni and Galli~\cite{GovoniLargeScaleGW2015} developed a large-scale GW formulation that avoids explicit dielectric-matrix inversion and exploits separable representations of the Green function and screened Coulomb interaction. Most recently, interpolative separable density fitting has been combined with the Sherman-Morrison-Woodbury identity to accelerate the dielectric inversion and screened Coulomb interaction in large-scale plane-wave GW calculations~\cite{GWWoodbury}.
The present method differs in both the origin and role of the reduced
representation. Here, the low-rank factors are derived directly from a generalized
eigenbasis of the structure-aware transverse Poisson operator, rather than from
a compression of orbital-product space.

This paper is organized as follows. Section~\ref{sec:background} introduces the Coulomb kernel and Lindhard
response. Section~\ref{sec:modal} derives the modal kernel, its truncation
control, and the inverse-free screening solve. Section~\ref{sec:application}
tests screened interface-impurity transport in a gated Si nanoribbon and
benchmarks the method against direct P2DF1D screening. Section~\ref{sec:conclusion}
summarizes the findings.

\section{Background}
\label{sec:background}

\subsection{Structure-aware Coulomb kernel}
\label{sec:coulomb}
The formulation that follows heavily relies on the notion of pair density which is defined in the space of subband pairs.
The transverse (cross-sectional) electronic structure is described by a set of orthonormal
wavefunctions $\{\psi_i(\rperp)\}$ obtained on the same transverse mesh
used for the device electrostatics. The canonical real space wavefunctions are orthonormal $\int d^2 r_\perp\,
\psi_i^{*}(\rperp)\psi_j(\rperp)=\delta_{ij}$, where $\rperp$ is the transverse
coordinate. A subband pair is the index couple $p=(i,j)$. Its pair density is
\begin{equation}
  n_p(\rperp) \equiv \psi_i^{*}(\rperp)\,\psi_j(\rperp).
  \label{eq:pairdensity}
\end{equation}
Pairs with negligible occupation differences over the sampled $(k,q)$ grid
are pruned, leaving $N_p\leq N_s^2$ active pairs. The Coulomb and dielectric
operators are represented as dense $N_p\times N_p$ matrices in this basis.

The device electrostatics are governed, at fixed longitudinal wavevector $q$
(the Fourier conjugate of the transport coordinate $z$)~\cite{LeeSpector1985},
by the transverse
Poisson equation
\begin{equation}
  \gradperp\!\cdot\!\big[\epsilon(\rperp)\,\gradperp \phi_q(\rperp)\big]
  - \epsilon(\rperp)\,q^{2}\,\phi_q(\rperp)
  = -\rho_q(\rperp),
  \label{eq:poissonPDE}
\end{equation}
where $\epsilon(\rperp)$ is the position-dependent permittivity of the semiconductor,
gate dielectric and surrounding media. The potential $\phi_q(\rperp)$ is the transverse
electrostatic response at wavevector $q$, and $\rho_q(\rperp)$ is the source charge
density. The $q^{2}$ term is the Fourier image
of $-\partial_z^{2}$ from the transport direction, so Eq.~\eqref{eq:poissonPDE} is the ordinary Poisson equation for the
$q$-th Fourier component of the potential. Writing $\mathcal{L}_q$ for the
transverse operator on the left,
\begin{equation}
  \mathcal{L}_q\,\phi_q = -\rho_q,
  \qquad
  \phi_q(\rperp)=\int d^2 r'_\perp\, G_q(\rperp,\rperpp)\,\rho_q(\rperpp),
  \label{eq:green}
\end{equation}
where $G_q$ is the geometry-dependent Green's function defined by
$\mathcal{L}_q G_q(\rperp,\rperpp)=-\delta(\rperp-\rperpp)$ and $\rperpp$ is a
second transverse coordinate. The Green's function carries all of the dielectric
heterogeneity and boundary physics that pertains to electrostatics.

For each source pair $p'=(i',j')$ the pair density \eqref{eq:pairdensity} acts as a
source charge, $\rho_q^{(p')}=n_{p'}$ (charge in units of $e$), and generates the
linear potential response $\Delta\phi_q^{(p')}$ through the Green's function of
Eq.~\eqref{eq:green}. Projecting this response onto the observation pair $p$ gives
the pair-space Coulomb matrix
\begin{align}
  V_{p,p'}(q)
  &= \int d^2 r_\perp\, n_p^{*}(\rperp)\,\Delta\phi_q^{(p')}(\rperp) \nonumber\\
  &= \int d^2 r_\perp \int d^2 r'_\perp\,
     n_p^{*}(\rperp)\, G_q(\rperp,\rperpp)\, n_{p'}(\rperpp),
  \label{eq:Vpoisson}
\end{align}
where the second line makes the Green's-function structure explicit. $V_{p,p'}$
is the Coulomb interaction between the two pair densities mediated by the
structure-aware kernel $G_q$.
Equation~\eqref{eq:Vpoisson} is the structure-aware replacement for the
Bessel-function kernels of a homogeneous, unscreened
wire~\cite{LeeSpector1985}, as it respects geometry,
dielectric mismatch, and boundary conditions through $G_q$.

In the direct P2DF1D implementation used here, evaluating Eq.~\eqref{eq:Vpoisson}
involves one solve of the
P2DF1D for each of the $N_p$ pair sources at every $q$.
We use this source-by-source formulation to apply the Green's operator without
explicitly constructing and storing its full discrete kernel or evaluating
the double-integral projections. Constructing the full Green's function with
the same solver would instead require point-source back-substitutions for
each transverse source location ($\rperpp$) at fixed $q$. This needs to be followed by applying the Green's function on each pair density source term and then projecting the resulting potential back onto the pair density which together result in an expensive double integral for every $q$. Hence we follow the source-by-source formulation of the direct P2DF1D that avoids such expensive double integrals.
Each pair-source response (the solution of the P2DF1D with source term as pair density) is projected onto $N_p$ observation pairs. Once discretized on a transverse mesh
of $N_{\mathrm{eq}}$ nodes, the operator $\mathcal{L}_q$ must be assembled and factorized per
$q$. The solves become $N_p$ back-substitutions, and the projection is an
$\Order(N_p^{2}N_{\mathrm{eq}})$ contraction.

\subsection{Lindhard screening}
\label{sec:lindhard}

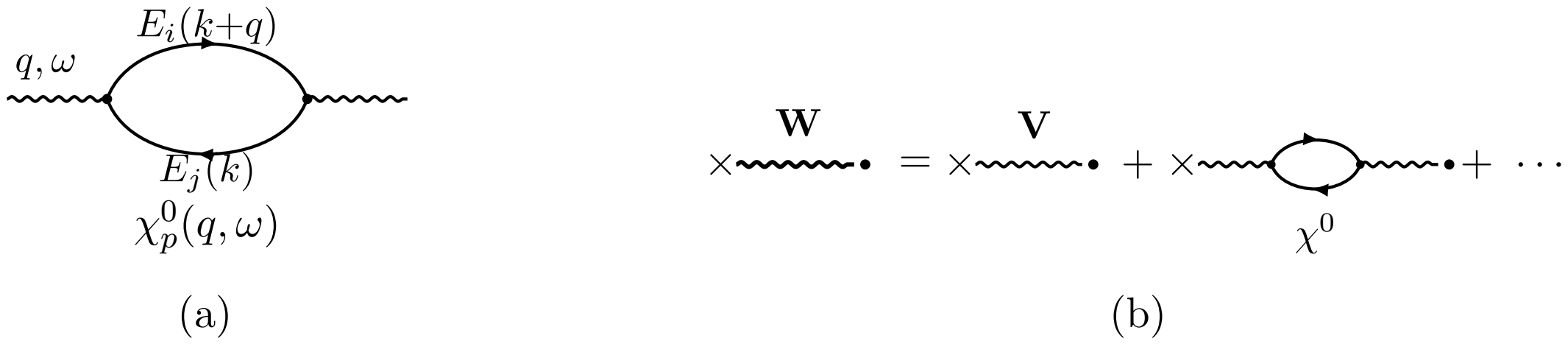
\begin{figure}
  \centering
  \begin{minipage}[b]{0.40\linewidth}\centering
    \begin{tikzpicture}[baseline]
      \coordinate (L) at (0,0);
      \coordinate (R) at (1.8,0);
      \draw[coulombline] (-0.9,0) -- (L);
      \draw[coulombline] (R) -- (2.7,0);
      \draw[fermionline] (L) to[out=70,in=110] (R);
      \draw[fermionline] (R) to[out=-110,in=-70] (L);
      \fill (L) circle (1.3pt);
      \fill (R) circle (1.3pt);
      \node[above] at (0.9,0.34) {\footnotesize $E_i(k{+}q)$};
      \node[below] at (0.9,-0.34) {\footnotesize $E_j(k)$};
      \node[above] at (-0.55,0.04) {\footnotesize $q,\omega$};
      \node at (0.9,-1.15) {$\chi^0_p(q,\omega)$};
    \end{tikzpicture}\\[6pt]
    {\small (a)}
  \end{minipage}\hfill
  \begin{minipage}[b]{0.58\linewidth}\centering
    \begin{tikzpicture}[baseline]
      \node at (0,0) {$\times$};
      \draw[coulombline, line width=1.1pt] (0.14,0) -- (1.2,0);
      \fill (1.3,0) circle (1.3pt);
      \node[above] at (0.7,0.12) {\footnotesize $\mathbf{W}$};
      \node at (1.75,0) {$=$};
      \node at (2.15,0) {$\times$};
      \draw[coulombline] (2.29,0) -- (3.25,0);
      \fill (3.35,0) circle (1.3pt);
      \node[above] at (2.82,0.10) {\footnotesize $\mathbf{V}$};
      \node at (3.75,0) {$+$};
      \node at (4.15,0) {$\times$};
      \draw[coulombline] (4.29,0) -- (4.95,0);
      \fill (4.95,0) circle (1.1pt);
      \draw[fermionline] (4.95,0) to[out=70,in=110] (5.75,0);
      \draw[fermionline] (5.75,0) to[out=-110,in=-70] (4.95,0);
      \fill (5.75,0) circle (1.1pt);
      \draw[coulombline] (5.75,0) -- (6.45,0);
      \fill (6.55,0) circle (1.3pt);
      \node at (5.35,-0.62) {\footnotesize $\chi^0$};
      \node at (7.15,0) {$+\ \cdots$};
    \end{tikzpicture}\\[6pt]
    {\small (b)}
  \end{minipage}
  \caption{\label{fig:feynman}%
    (a) The non-interacting polarizability bubble
    $\chi^0_p(q,\omega)$. A particle ($E_i(k{+}q)$) and a hole ($E_j(k)$)
    propagator closing into a loop between two density vertices, carrying
    momentum/energy $(q,\omega)$. (b) The random-phase-approximation series that
    dresses a bare interaction into the screened one. The screened
    interaction $\mathbf{W}$ equals the bare Coulomb kernel
    $\mathbf{V}$ plus all repeated insertions of the polarizability bubble
    $\chi^0$, $\mathbf{W}=\mathbf{V}+\mathbf{V}\chi^0\mathbf{V}+\cdots
    =\bm{\varepsilon}^{-1}\mathbf{V}$.}
\end{figure}

The non-interacting density response, the polarizability
$\chi^{0}$, is diagonal in the pair basis. For pair
$p=(i,j)$,
\begin{equation}
  \chi^{0}_{p}(q,\omega)
  = g_i\,\frac{1}{2\pi}\!\int\! dk\;
    \frac{f(E_i(k)) - f(E_j(k+q))}
         {E_i(k)-E_j(k+q)+\omega + i\eta},
  \label{eq:chi0}
\end{equation}
where $g_i$ is the spin/valley multiplicity of the subband and $f$ is the Fermi
occupation. The longitudinal subband dispersion at wavevector $k$ is $E_n(k)$.
The energy transfer is $\omega$, and $\eta$ is a Lorentzian broadening. The
polarizability bubble is shown in Fig.~\ref{fig:feynman}(a). In the static
limit ($\omega=0$, $\eta\to 0^{+}$) each $\chi^{0}_p$ is real and nonpositive, a
property used below and in the positivity of the dielectric response.

In the pair basis the RPA dielectric matrix~\cite{Adler1962,Wiser1963} is
\begin{equation}
  \eps(q,\omega) = \mI - \mV(q)\,\chio(q,\omega),
  \qquad
  \chio=\operatorname{diag}(\chi^0_{p}),
  \label{eq:eps}
\end{equation}
where $\mV(q)$ is the Coulomb matrix of Eq.~\eqref{eq:Vpoisson}, $\mI$ the
$N_p\times N_p$ identity, and $\chio$ the diagonal matrix of pair
polarizabilities. The RPA series dressing the bare interaction is illustrated
in Fig.~\ref{fig:feynman}(b). The screened interaction $\mW$ obeys the Dyson relation
\begin{equation}
  \mW = \mV + \mV\,\chio\,\mW = \epsinv\,\mV.
  \label{eq:dyson}
\end{equation}

In practice the inverse is only ever applied to a right-hand side.
For a given transport wavevector $q$ the bare matrix elements of a scattering
channel are assembled into a dense operand
$\mB(q)\in\mathbb{C}^{N_p\times N_c}$ by flattening them in the pair basis.
Each column represents one source, such as an
ionized-impurity charge center with $N_c$ representing the number of such centers or scattering 'channels'. The
screened elements $\mS(q)$ are the single product
\begin{equation}
  \mS(q) = \epsinv(q,\omega{=}0)\,\mB(q),
  \qquad \mS,\mB\in\mathbb{C}^{N_p\times N_c}.
  \label{eq:apply}
\end{equation}
Two features of~\eqref{eq:apply} are important to note. $\epsinv$ enters
only as the linear map $\mB\mapsto\epsinv\mB$ and each row of $\epsinv$ is applied exactly once with $\mB(q)$ already
available at the moment of application. There is thus no reuse to amortize a
stored inverse against the case in which one solves
$\eps\mS=\mB$ rather than forming $\epsinv$ and multiplying.

\textit{For the sake of brevity, the screening formalism described here is for an electron gas
represented by a $k$-independent transverse Hamiltonian. The envelopes
$\psi_i(\rperp)$ and hence the pair densities~\eqref{eq:pairdensity} are the same
for every $k$. The $k$ integral~\eqref{eq:chi0} can therefore be carried out before any Coulomb
projection. The full screening theory for $k$-dependent Hamiltonians is developed in Appendix~\ref{app:kdep}.
where the polarizability bubble is kept resolved in $k$. The
computational framework presented next applies equally to both as it acts on
the P2DF1D problem and the projected Coulomb kernel, which are
independent of how the polarizability is resolved.}

\section{Eigenbasis-expansion formalism}
\label{sec:modal}
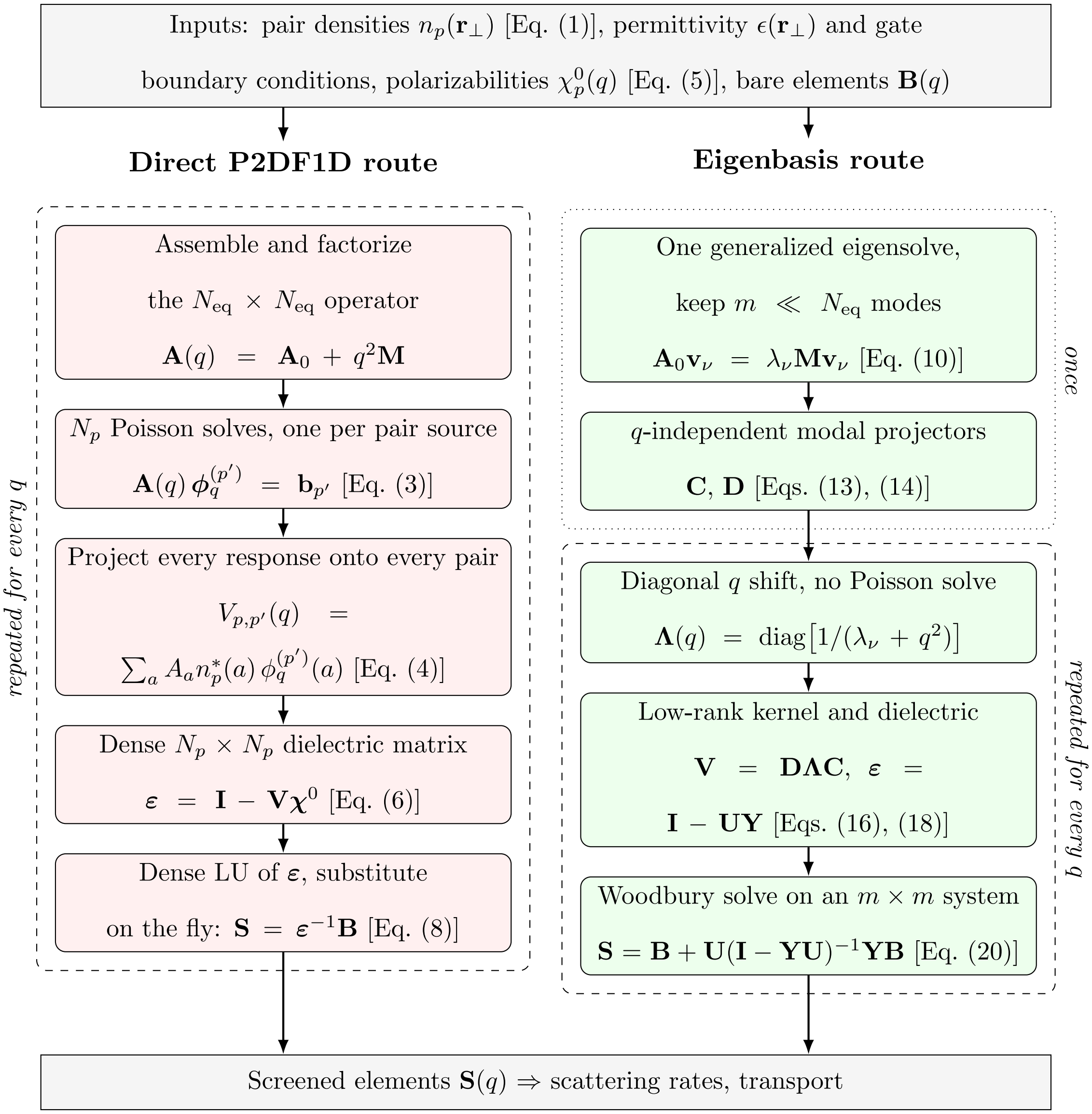
\begin{figure}[!htbp]
  \centering
  \begin{tikzpicture}[
      node distance=4mm,
      routenode/.style={procnode, text width=6.0cm},
      directnode/.style={routenode, fill=red!6},
      eigennode/.style={routenode, fill=green!7},
      loopbox/.style={draw, dashed, rounded corners, inner sep=2.5mm},
    ]
    \node[ionode, text width=13.6cm] (in) at (0,0)
      {Inputs: pair densities $n_p(\rperp)$ [Eq.~\eqref{eq:pairdensity}],
       permittivity $\epsilon(\rperp)$ and gate boundary conditions,
       polarizabilities $\chi^0_p(q)$ [Eq.~\eqref{eq:chi0}], bare elements $\mB(q)$};

    \node[font=\small\bfseries] (dt) at (-3.6,-1.45) {Direct P2DF1D route};
    \node[directnode, below=6mm of dt] (d1)
      {Assemble and factorize the $N_{\mathrm{eq}}\times N_{\mathrm{eq}}$ operator\\
       $\mA(q)=\mA_0+q^{2}\mM$};
    \node[directnode, below=of d1] (d2)
      {$N_p$ Poisson solves, one per pair source\\
       $\mA(q)\,\vphi_q^{(p')}=\vb_{p'}$ [Eq.~\eqref{eq:green}]};
    \node[directnode, below=of d2] (d3)
      {Project every response onto every pair\\
       $V_{p,p'}(q)=\sum_a A_a n_p^{*}(a)\,\phi_q^{(p')}(a)$
       [Eq.~\eqref{eq:Vpoisson}]};
    \node[directnode, below=of d3] (d4)
      {Dense $N_p\times N_p$ dielectric matrix\\
       $\eps=\mI-\mV\chio$ [Eq.~\eqref{eq:eps}]};
    \node[directnode, below=of d4] (d5)
      {Dense LU of $\eps$, substitute\\
       on the fly: $\mS=\epsinv\mB$ [Eq.~\eqref{eq:apply}]};

    \node[font=\small\bfseries] (et) at (3.6,-1.45) {Eigenbasis route};
    \node[eigennode, below=6mm of et] (e1)
      {One generalized eigensolve, keep $m\ll N_{\mathrm{eq}}$ modes\\
       $\mA_0\vv_\nu=\lambda_\nu\mM\vv_\nu$ [Eq.~\eqref{eq:geneig}]};
    \node[eigennode, below=of e1] (e2)
      {$q$-independent modal projectors\\
       $\mC$, $\mD$ [Eqs.~\eqref{eq:cproj},~\eqref{eq:dproj}]};
    \node[eigennode, below=7mm of e2] (e3)
      {Diagonal $q$ shift, no Poisson solve\\
       $\bLam(q)=\operatorname{diag}\!\big[1/(\lambda_\nu+q^{2})\big]$};
    \node[eigennode, below=of e3] (e4)
      {Low-rank kernel and dielectric\\
      $\mV=\mD\bLam\mC$, \ $\eps=\mI-\mU\mY$
       [Eqs.~\eqref{eq:Vmatrix},~\eqref{eq:lowrankeps}]};
    \node[eigennode, below=of e4] (e5)
      {Woodbury solve on an $m\times m$ system\\
      $\mS=\mB+\mU(\mI-\mY\mU)^{-1}\mY\mB$ [Eq.~\eqref{eq:woodbury}]};

    \node[ionode, text width=13.6cm, below=14mm] (out) at (d5.south -| in.south)
      {Screened elements $\mS(q)$ $\Rightarrow$ scattering rates, transport};

    \begin{scope}[on background layer]
      \node[loopbox, fit=(d1)(d5),
        label={[rotate=90, anchor=south, font=\footnotesize\itshape]west:repeated for every $q$}] {};
      \node[loopbox, dotted, fit=(e1)(e2),
        label={[rotate=-90, anchor=south, font=\footnotesize\itshape]east:once}] {};
      \node[loopbox, fit=(e3)(e5),
        label={[rotate=-90, anchor=south, font=\footnotesize\itshape]east:repeated for every $q$}] {};
    \end{scope}

    \draw[flowarr] (in.south -| dt) -- (dt);
    \draw[flowarr] (in.south -| et) -- (et);
    \foreach \a/\b in {d1/d2, d2/d3, d3/d4, d4/d5, e1/e2, e2/e3, e3/e4, e4/e5}
      \draw[flowarr] (\a) -- (\b);
    \draw[flowarr] (d5.south) -- (d5.south |- out.north);
    \draw[flowarr] (e5.south) -- (e5.south |- out.north);
  \end{tikzpicture}
  \caption{\label{fig:routes}%
    Schematic comparison of the two routes to computing the screened matrix elements.
    Left: the direct P2DF1D route repeats, at every longitudinal wavevector $q$,
    a sparse factorization, $N_p$ potential response builds, an $\Order(N_p^{2}N_{\mathrm{eq}})$
    projection, and a dense $N_p\times N_p$ assembly of the dielectric
    matrix, which helps yield $\mS$. Right: the
    eigenbasis route moves all Poisson work into a single, $q$-independent
    generalized eigendecomposition and projection. Each $q$ then costs only a
    diagonal rescaling of $m$ modes and a Woodbury solve on an $m\times m$
    system ($m\ll N_p$). }
\end{figure}

The prescription given in Sec.~\ref{sec:background} spends much of its effort solving
the same transverse operator for all pair densities and shifted for many values of $q$.
It then uses the dense dielectric matrix to compute the screened interaction from the bare interaction. The key structural fact to note here is that $q$ enters the transverse operator
in a single, rank-preserving way. In this section, we develop an eigenbasis-based
formalism, analogous to spectral methods for solving PDEs, that exploits this
structure of the P2DF1D equation to reduce the computational cost of the direct
route. Fig.~\ref{fig:routes} presents a compact visual summary of the eigenbasis-expansion formalism (and its contrasts to the direct P2DF1D route) for clarity and rapid reference. This section covers the mathematical details of the formalism.

We discretize~\eqref{eq:poissonPDE} on the transverse mesh used for the device Poisson solver.
We choose a finite-volume scheme, but this formalism can be extended to finite elements as well.
Collecting the $q$-independent and $q$-dependent parts, the nodal operator splits
as
\begin{equation}
  \mathcal{L}_q \;\longrightarrow\;
  \mA(q) = \mA_0 + q^{2}\,\mM,
  \label{eq:opsplit}
\end{equation}
where $\mA_0$ is the finite-volume flux matrix of
$-\gradperp\!\cdot(\epsilon\gradperp)$ and $\mM=\operatorname{diag}(\epsilon_a A_a)$ is the
strictly positive diagonal control-area matrix multiplying $q^{2}$. Here $A_a$ is
the area of the finite-volume (Voronoi) cell of mesh
node $a$ on the 2D transverse mesh, and $\epsilon_a$ is the area-weighted
permittivity of that cell.
The nodal solve for a source $\vb$ is $\mA(q)\,\vphi_q=\vb$, and the load
$b_a=\rho_a A_a$ is independent of $q$.

\subsection{Generalized eigenbasis}
\label{sec:eigenbasis}
With $\mA_0$ symmetric and $\mM$ is symmetric positive definite, the pencil
$(\mA_0,\mM)$ has a complete set of generalized eigenpairs
$\{(\lambda_\nu,\vv_\nu)\}_{\nu=1}^{N_{\mathrm{eq}}}$ satisfying
\begin{equation}
  \mA_0\,\vv_\nu = \lambda_\nu\,\mM\,\vv_\nu,
  \qquad
  \vv_\nu^{\top}\mM\,\vv_{\nu'} = \delta_{\nu\nu'},
  \qquad \lambda_\nu \ge 0,
  \label{eq:geneig}
\end{equation}
with the eigenvectors being $\mM$-orthonormal and complete. For any nodal
vector $\mathbf{x}$, its coefficient along mode $\nu$ is
$c_\nu=\vv_\nu^{\top}\mM\mathbf{x}$, and the complete basis then reconstructs it exactly
as $\mathbf{x}=\sum_\nu c_\nu\vv_\nu$ \cite{Parlett1998,GolubVanLoan2013}.

Expanding $\vphi_q=\sum_\nu\alpha_\nu\vv_\nu$ and using
$\mA(q)\vv_\nu=(\lambda_\nu+q^{2})\mM\vv_\nu$,
\begin{equation}
  \mA(q)\vphi_q = \mM\sum_\nu \alpha_\nu(\lambda_\nu+q^{2})\vv_\nu = \vb
  \;\Longrightarrow\;
  \alpha_\nu = \frac{\vv_\nu^{\top}\vb}{\lambda_\nu+q^{2}},
  \label{eq:modalcoef}
\end{equation}
so that, for every $q$ and with no further factorization,
\begin{equation}
  \boxed{\;
  \vphi_q = \sum_\nu \frac{\vv_\nu^{\top}\vb}{\lambda_\nu+q^{2}}\;\vv_\nu .
  \;}
  \label{eq:modalphi}
\end{equation}
In other words, Eqs.~\eqref{eq:modalcoef} and~\eqref{eq:modalphi} are simply the
P2DF1D equation~\eqref{eq:poissonPDE} solved by expanding the potential in the
eigenmodes of its own $q$-independent operator, rather than by a fresh
solve at every $q$.
Equation~\eqref{eq:modalphi} is exact when all $N_{\mathrm{eq}}$ modes are retained. The
repeated P2DF1D solve can be traded for a one-time eigendecomposition, after which each
$q$ is a diagonal shift. The solution converges with increasing size of the retained basis and kernel truncation error is bounded by modal weight in Sec.~\ref{sec:trunc}.

For pure-Neumann boundary conditions, $\mA_0$ has a constant null mode with
$\lambda_0=0$. This occurs for a floating nanowire
whose surrounding dielectric is truncated by a zero-flux boundary.
The null mode contributes a term $\propto(\vv_0^{\top}\vb)/q^{2}$ that
represents the physical long-range Coulomb divergence. Since $\vv_0$ is uniform
in the transverse plane, its source projection is proportional to the integrated
pair density, $\vv_0^{\top}\vb_{p'}\propto\int n_{p'}=\delta_{i'j'}$ for
$p'=(i',j')$. Thus, subband orthonormality makes this projection vanish for
off-diagonal pairs ($i'\neq j'$).
For diagonal ($i'=j'$) pairs, the null mode produces an electrostatic potential that is uniform along the plane of the wire cross-section.
It varies as $e^{iqz}$ along the wire and therefore produces a longitudinal electric field and a long-range
$1/q^2$ Coulomb contribution. This is reminiscent of
the 1D Coulomb interaction of a uniform line charge. As in other Coulomb
problems, this $q\to0$ singularity can be handled by standard means, like
separating the singular long-range term and treating it analytically (Thomas-Fermi limit) or by compensating the net charge with a uniform neutralizing background~\cite{Mahan2000,GiulianiVignale2005}.

With a Dirichlet boundary condition, such as a grounded
gate electrode, the Dirichlet nodes are eliminated from the unknowns and every
eigenvector vanishes there. $\mA_0$ is then symmetric positive definite and has no
null mode. The lowest eigenvalue $\lambda_1>0$ is set by the distance from the
carriers to the electrode. All modal weights $1/(\lambda_\nu+q^{2})$ then stay finite
as $q\to0$, so the kernel has no $1/q^{2}$ divergence. Physically, the image
charge on the electrode cuts off the long-range Coulomb tail. This is the case for the gated nanoribbon discussed in
Sec.~\ref{sec:application}.

\subsection{Projected Coulomb kernel in the eigenbasis}
\label{sec:projkernel}
We next consider the projected Coulomb kernel $V_{p,p'}(q)$ defined in
Eq.~\eqref{eq:Vpoisson}. Under finite volume discretization, with the nodal
control areas $A_a$ of Eq.~\eqref{eq:opsplit} as quadrature weights, this becomes
$V_{p,p'}(q)=\sum_a A_a n_p^{*}(a)\phi_q^{(p')}(a)$.
We define the two $q$-independent projection sets
\begin{align}
  c_{\nu,p'} &= \vv_\nu^{\top}\vb_{p'}
     && \text{(source projection onto mode $\nu$)}, \label{eq:cproj}\\
  d_{p,\nu}  &= \sum_a A_a\, n_p^{*}(a)\,\vv_\nu(a)
     && \text{(pair-density projection onto mode $\nu$)}, \label{eq:dproj}
\end{align}
both computed once, since they depend on neither $q$ nor $\omega$. Substituting
the modal potential~\eqref{eq:modalphi} into~\eqref{eq:Vpoisson} gives the
kernel in pair density basis as
\begin{equation}
  \boxed{\;
  V_{p,p'}(q) = \sum_\nu
    \frac{d_{p,\nu}\,c_{\nu,p'}}{\lambda_\nu+q^{2}} .
  \;}
  \label{eq:Vmodal}
\end{equation}
In matrix form, with $\mD\in\mathbb{C}^{N_p\times m}$ ($D_{p\nu}=d_{p,\nu}$),
$\mC\in\mathbb{C}^{m\times N_p}$ ($C_{\nu p'}=c_{\nu,p'}$) and
$\bLam(q)=\operatorname{diag}\!\big(1/(\lambda_\nu+q^{2})\big)$,
\begin{equation}
  \mV(q) = \mD\,\bLam(q)\,\mC,
  \label{eq:Vmatrix}
\end{equation}
where $m$ is the number of retained generalized eigenmodes of the pencil $(\mA_0,\mM)$. Notably, the entire $q$-dependence has collapsed onto the scalar shifts
$1/(\lambda_\nu+q^{2})$. Because those shifts depend on $q$ only through $q^{2}$,
the kernel is even, $\mV(-q)=\mV(q)$, by this construction.

\subsection{Mode truncation and error control}
\label{sec:trunc}
The pair densities $n_p=\psi_i^{*}\psi_j$ are products of smooth confinement
envelopes, so their projections $d_{p,\nu}$ and $c_{\nu,p'}$ onto the generalized
modes eventually decay but need not decrease monotonically. More oscillatory
pair densities, often involving higher subbands, can have appreciable weight at
higher mode indices and require more retained modes. On the other hand, the high-$\lambda_\nu$
contributions are further suppressed by the $1/(\lambda_\nu+q^{2})$ weight.
Retaining the lowest $m\ll N_{\mathrm{eq}}$ modes, the truncation error of a kernel
element is bounded by the neglected modal weight,
\begin{equation}
  \big|\,V_{p,p'}(q)-V^{(m)}_{p,p'}(q)\,\big|
  \;\le\; \sum_{\nu>m}\frac{|d_{p,\nu}\,c_{\nu,p'}|}{\lambda_\nu+q^{2}}
  \;\le\; \frac{1}{\lambda_m}\sum_{\nu>m}|d_{p,\nu}\,c_{\nu,p'}|,
  \label{eq:truncerr}
\end{equation}
which establishes systematic convergence with the mode count or modal-energy cutoff.
In practice, convergence is monitored by increasing the retained basis until the dielectric response or target observable stabilizes.
In the complete-basis limit $m\to N_{\mathrm{eq}}$ the expansion is exact, so the method is a
controlled truncation of the P2DF1D derived kernel.

\subsection{Screened matrix elements via a low-rank solve}
\label{sec:woodbury}
Having the Coulomb kernel computed using modal acceleration, we turn our focus on to calculating the dielectric matrix in pair density basis. Interestingly, the same projectors that accelerate the Coulomb kernel also eliminate the dense dielectric inversion. Substituting the kernel~\eqref{eq:Vmatrix} into
the dielectric~\eqref{eq:eps} casts $\eps$ as
\begin{equation}
  \eps = \mI - \mV\chio = \mI - \mU\mY,
  \label{eq:lowrankeps}
\end{equation}
with the $q$-dependent left and right factors
\begin{equation}
  \mU \equiv \mD\,\bLam(q)\in\mathbb{C}^{N_p\times m},
  \qquad
  \mY \equiv \mC\,\chio\in\mathbb{C}^{m\times N_p},
  \label{eq:UWdef}
\end{equation}
where $\chio=\operatorname{diag}(\chi^0_{p'})$. Applying the
Sherman--Morrison--Woodbury identity \cite{GolubVanLoan2013,Hager1989} to the
screened interaction~\eqref{eq:apply} yields the screened elements
without ever forming an $N_p\times N_p$ inverse. The result is
\begin{equation}
  \boxed{\;
  \mS = \epsinv\mB
      = \mB + \mU\,\big(\mI-\mY\mU\big)^{-1}\,\big(\mY\mB\big).
  \;}
  \label{eq:woodbury}
\end{equation}
The only inversion needed is that of the small $m\times m$ matrix
$\mathbf{K}\equiv\mI-\mY\mU$. Operationally, one first forms $\mY\mB$
($\Order(mN_pN_c)$) and assembles and factors $\mathbf{K}$
($\Order(m^{2}N_p)$). One then solves the $m\times m$ system against $\mY\mB$ and
back-projects through $\mU$ ($\Order(mN_pN_c)$). The construction reuses exactly
the $\mD,\mC,\bLam$ objects already built for the modal kernel and touches the
pair space only through the skinny factors $\mU$ and $\mY$ and never through a dense $N_p\times N_p$ operator.

\section{Application: Interface impurity scattering}
\label{sec:application}
As an application we study the interface charged impurity limited
electron mobility of a gated silicon nanoribbon, computed within a
self-consistent 2D Schr\"odinger--Poisson (SP2D) and linearized Boltzmann transport
equation (LBTE) framework. The impurity matrix elements are screened by the
low-rank Lindhard screening operator developed above.

\subsection{Premise}
\label{sec:app-nanoribbon}
\begin{figure}[!htbp]
  \centering
  \includegraphics[width=\linewidth]{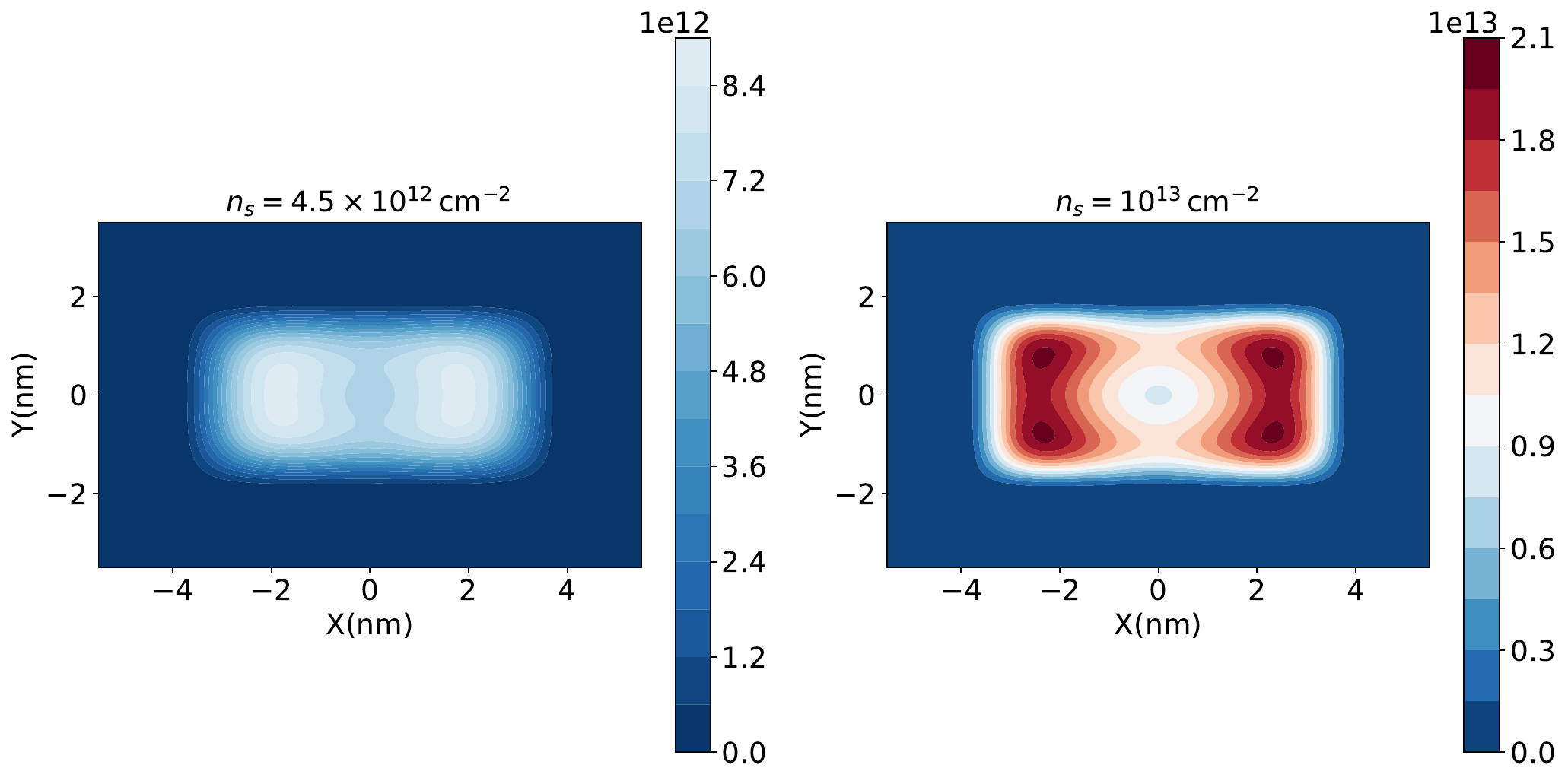}
  \caption{\label{fig:chargedensity}%
    Self-consistent SP2D electron density in the transverse cross-section of
    the silicon nanoribbon at sheet densities
    $n_s=4.5\times10^{12}$ and $10^{13}\,\mathrm{cm}^{-2}$. }
\end{figure}

The prototype device is a thin silicon channel wrapped by a gate-oxide (SiO$_2$) shell and
an enclosing gate electrode. A transverse slice of the ribbon is shown in
Fig.~\ref{fig:ribbon}. Unlike that schematic, the simulated gate stack has
no high-$\kappa$ layer. Adding one would only change the permittivity
$\epsilon(\rperp)$ that enters $\mA_0$ and $\mM$, so it is orthogonal to the
formalism studied here. Transport is along the ribbon axis $z$ (out of the slice
plane), while the electrons are confined in the transverse cross-section
$\rperp=(x,y)$. The Poisson solves impose a Dirichlet boundary condition at the gate electrode.
Charged defects sit along the Si/SiO$_2$ interface, where the
dielectric mismatch and the fixed interface charge make Coulomb scattering an
important mobility limiter.
Figure~\ref{fig:chargedensity} shows the self-consistent SP2D electron density
in the transverse cross-section at two sheet densities. With increasing sheet
density, the electrons are drawn closer toward the gated Si/SiO$_2$ interfaces,
increasing their overlap with the interface charge centers. This enhances the bare interaction, but also modulates screening in a non-local manner.

\begin{figure}
  \centering
  \begin{tikzpicture}[node distance=5mm and 8mm]
    \node[procnode] (sp2d) {SP2D self-consistent\\ Schr\"odinger--Poisson};
    \node[ionode, below=of sp2d] (estruct)
      {Electronic structure\\ $\psi_n(\rperp),\,E_n(k)$};
    \node[procnode, below left=8mm and 2mm of estruct] (phon)
      {Acoustic + Optical\\ phonon couplings};
    \node[procnode, below right=8mm and 2mm of estruct] (source)
      {P2DF1D point source\\ $\rho_q(\rperp)=\delta(\rperp-\rc)$};
    \node[procnode, below=of source] (green)
      {Impurity Green's fn.\\ $G_q(\rperp,\rc)$ };
    \node[procnode, below=of green] (bare)
      {Bare elements\\ $\mB(q)$ [Eq.~\eqref{eq:bareimp}]};
    \node[procnode, below=of bare] (screen)
      {Low-rank Lindhard screening\\ $\mS=\epsinv\mB$ [Eqs.~\eqref{eq:woodbury},\eqref{eq:screenimp}]};
    \node[procnode, below=10mm of screen] (fgr)
      {Fermi golden rule rates\\ $1/\tau_n(k)$ [Eq.~\eqref{eq:fgr}]};
    \node[ionode, below=of fgr] (lbte) {LBTE $\Rightarrow$ mobility $\mu$};
    \draw[flowarr] (sp2d) -- (estruct);
    \draw[flowarr] (estruct) -- (phon.north);
    \draw[flowarr] (estruct.south) |- (bare.west);
    \draw[flowarr] (source) -- (green);
    \draw[flowarr] (green) -- (bare);
    \draw[flowarr] (bare) -- (screen);
    \draw[flowarr] (phon.south) |- (fgr.west);
    \draw[flowarr] (screen.south) -- (fgr.north);
    \draw[flowarr] (fgr) -- (lbte);
  \end{tikzpicture}
  \caption{\label{fig:simflow}%
    Simulation flow. An SP2D self-consistent solution at gate bias $V_g$ sets the
    electronic structure, which feeds the phonon couplings and the bare
    interface-impurity matrix elements. A P2DF1D solve with a point source at
    the impurity location yields the Green's function used to form $\mB(q)$,
    which is screened by the low-rank Lindhard operator
    $\mS=\epsinv\mB$. Phonon and screened impurity scatterings enter Fermi's golden rule and the
    resulting rates build LBTE for the
    mobility $\mu(V_g)$.}
\end{figure}
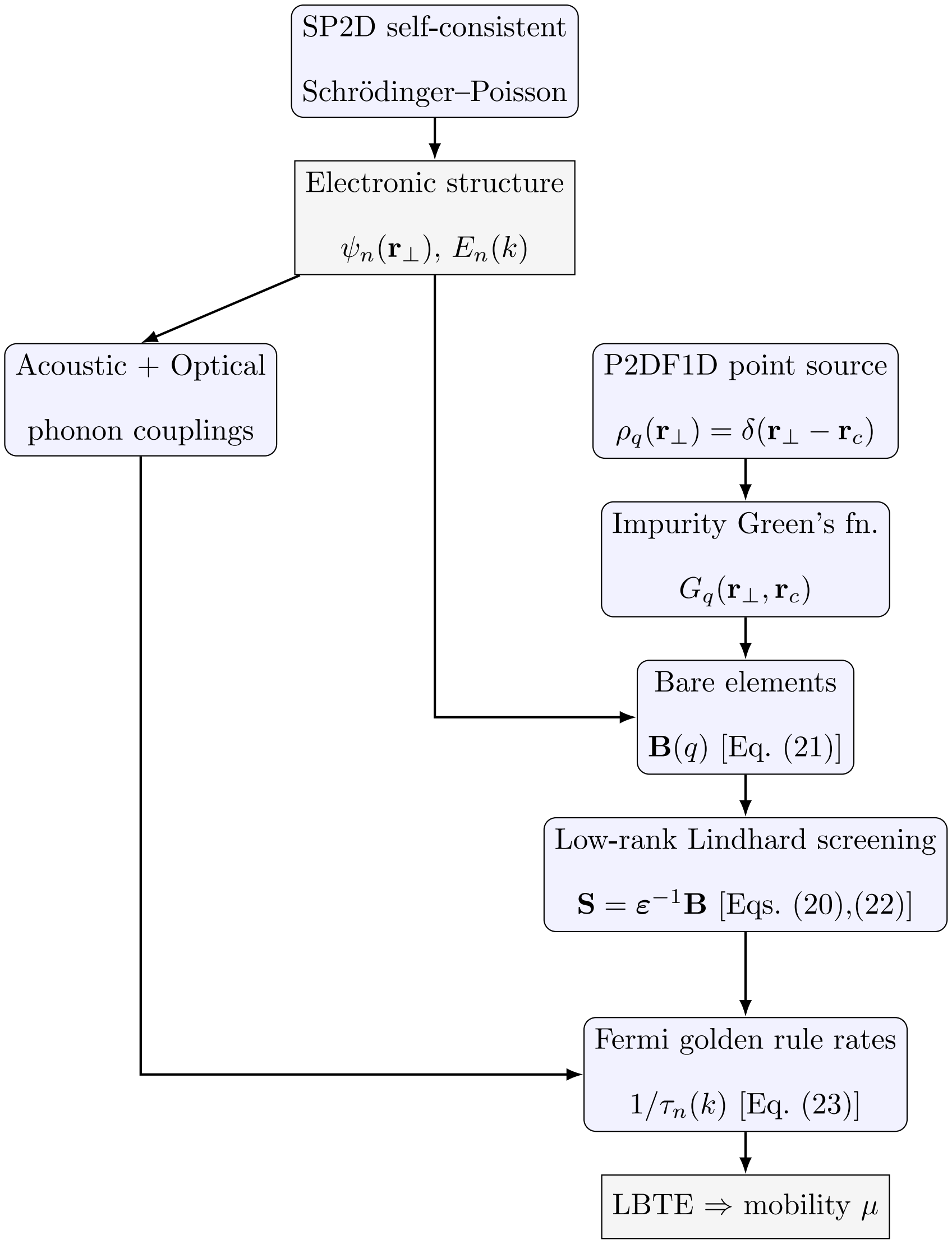

For each gate bias $V_g$ the self-consistent SP2D solution provides the
transverse subband wavefunctions $\psi_n(\rperp)$ and the longitudinal
dispersions $E_n(k)$ that define the pair basis of
Sec.~\ref{sec:coulomb}. The details of the electronic structure are standard and are discussed to some extent in the Sec.~\ref{sec:screenedtransport}. The mobility $\mu(V_g)$ then follows from LBTE
solve that includes acoustic-phonons, optical-phonons, and interface-impurity
scattering. The first two provides a baseline scattering rate while the interface-impurity scattering mechanism is the one where the present screening machinery enters. The overall simulation flow is summarized in Fig.~\ref{fig:simflow}.

A charged center at an interface point $\rc$ produces an electrostatic perturbation given by the P2DF1D Green's function $G_q$ of Eq.~\eqref{eq:green}.
The source is now a point at $\rc$ rather than a pair density. Projecting this potential onto the
subband pair $p=(n,n')$ gives the bare interface-impurity matrix element,
\begin{equation}
  b_p(q;\rc) = e\int d^2 r_\perp\, n_p^{*}(\rperp)\,G_q(\rperp,\rc),
  \label{eq:bareimp}
\end{equation}
which is structurally identical to the Coulomb-kernel projection~\eqref{eq:Vpoisson}
with the observation source replaced by the impurity Green's function. Collecting
the $N_c$ interface charge centers as the columns of
$\mB(q)\in\mathbb{C}^{N_p\times N_c}$, the screened matrix elements are the
single low-rank application
\begin{equation}
  \mS(q) = \epsinv(q,\omega{=}0)\,\mB(q),
  \label{eq:screenimp}
\end{equation}
evaluated not by forming $\epsinv$ but by the Sherman--Morrison--Woodbury
solve~\eqref{eq:woodbury} on the $m\times m$ matrix. Here
$s_p(q;\rc)$ is the entry of $\mS(q)$ for pair $p$
and the column corresponding to the charge center at $\rc$. The screened
elements feed Fermi's golden rule, giving the momentum-resolved
interface-impurity scattering rate
\begin{equation}
  \frac{1}{\tau_n(k)} = \frac{2\pi}{\hbar}\sum_{n',k'}
    \int_{\partial\Omega_{\mathrm{Si}}}d\ell_c\,N_{\mathrm{imp}}(\rc)\,
    \big|s_{(n,n')}(q;\rc)\big|^{2}\,
    \delta\!\big(E_n(k)-E_{n'}(k')\big),
  \label{eq:fgr}
\end{equation}
where $q=k'-k$ and $\partial\Omega_{\mathrm{Si}}$ is the Si/SiO$_2$ interface in
the transverse slice. Its line element is $d\ell_c$, and $N_{\mathrm{imp}}(\rc)$ is the charge-center density
per unit interface area. These rates,
combined with the phonon rates, close the linearized Boltzmann equation whose
solution yields the gate-dependent mobility $\mu(V_g)$.

In the present transport simulations, the bare impurity Green's functions
$G_q$ in Eq.~\eqref{eq:bareimp} are computed by direct P2DF1D solves for
the point-charge sources. The eigenbasis acceleration is applied to the
Lindhard Coulomb kernel and the subsequent screening of the resulting bare
columns $\mB(q)$, not to the construction of those columns. Because the
impurity Green's functions solve the same transverse Poisson PDE as the
screening kernel with different sources, extending the modal expansion to
their construction is possible in principle but is outside the scope of the
present implementation and timing comparisons.

\subsection{Impact on screened transport}
\label{sec:screenedtransport}
Before turning to the results, we underscore the scope of what follows. The acceleration formalism prsented in this paper is
agnostic to the choice of the Hamiltonian or the nature of the electronic structure. It operates on the Coulomb
kernel and Dyson equation as linear-algebraic objects and never references the model from which
the single-particle states are obtained. Any Hamiltonian that furnishes a
band structure and wavefunctions feeds the proposed methodology the same way.
This includes model Hamiltonians such as tight-binding, $k\!\cdot\!p$, or pseudopotential models as well as \textit{ab initio} Hamiltonians. We used a tensor effective-mass based Hamiltonian here because it is the lightest model that still exercises every step of the pipeline. The transport results below
should therefore be read as a demonstration of the compute formalism, and not as a quantitative prediction or physical insight into transport limiting physics for the system studied here.

\begin{figure}[!htbp]
  \centering
  \IfFileExists{screening_transport.pdf}{%
    \includegraphics[width=\linewidth]{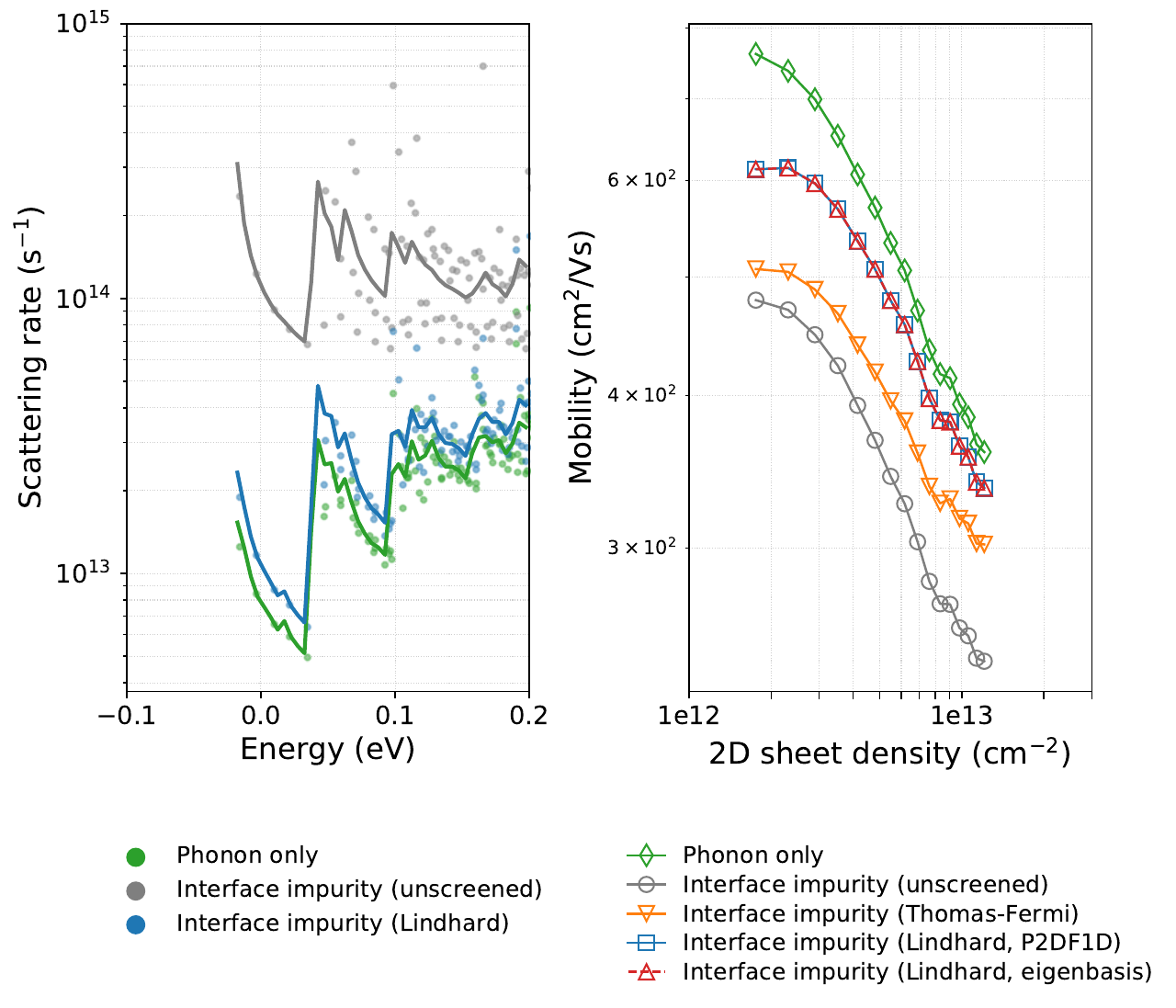}}{%
    \fbox{\parbox[c][3.2cm][c]{\linewidth}{\centering\footnotesize
      Run \texttt{make\_mobility\_figure.py} to generate
      \texttt{screening\_transport.pdf}.}}}
  \caption{\label{fig:mobility}%
    Impact of screening on transport. Left: Scattering rate versus
    carrier energy with trendlines for visual guidance. Unscreened impurity scattering adds substantially to the
    phonon-only rate, and screening then lowers that added rate by about an
    order of magnitude. Right: net electron
    mobility versus two-dimensional sheet density. Adding
    unscreened impurity scattering to the phonon-only baseline changes the
    result qualitatively, and screening changes it qualitatively again.
    Thomas--Fermi screening recovers only part of the Lindhard correction.
    The two Lindhard routes are indistinguishable, confirming that the
    eigenbasis route preserves screening fidelity. Their mobilities differ by
    less than 0.02\% at every bias.}
\end{figure}

Beyond the kernel-level checks in Sec.~\ref{sec:benchmark}, the transport results
test whether the screening fidelity survives all the way through to a measurable
transport quantity. Figure~\ref{fig:mobility} makes this case in two panels.
The eigenbasis-screened mobility calculations retain $m=100$ spatial eigenmodes.
The left panel shows the microscopic consequence of the screening effect through the
scattering rate as a function of carrier energy. It compares phonon scattering alone with
phonon scattering combined with either unscreened or screened interface impurities.The right
panel propagates this microscopic change to the device level. It reports the net
low-field electron mobility of the nanowire as a function of the
two-dimensional sheet density as the gate bias sweeps across the operating
window.

A few key observations to be noted here are as follows. Ionized-impurity scattering adds a significant contribution to the phonon-only baseline and including it without screening depresses
the mobility well below the phonon-only curve. Second, screening adds a significant correction and the scattering rates differ
qualitatively (like its dependence on carrier energy), not just quantitatively. Therefore, a model that omits screening would mispredict the
mobility--density characteristic and any device-level conclusion drawn from it
would be unreliable. The Thomas--Fermi model, which keeps only the
long-wavelength limit of the response and uses a slice-averaged charge density to map screening strength, recovers only part of this correction.
Its mobility lies between the unscreened and Lindhard curves at every density,
so the structure-aware Lindhard treatment matters quantitatively. The third observation is the most important for this work.
The two Lindhard-screened curves visually lie on top of one another across the entire density range.
These use the direct P2DF1D solve and the eigenbasis expansion. The
eigenbasis route, despite replacing the dense per-$q$ inverse with a low-rank
Woodbury update, incurs no discernible loss of transport accuracy. It reproduces
the reference implementation's mobility to within 0.02\% at every bias.
Because the acceleration acts on the Coulomb kernel and dielectric response
after the electronic-structure inputs are supplied, the formulation can also
be coupled to other Hamiltonians. An example of that is shown in Appendix~\ref{app:kdep}.

\begin{figure}[!ht]
  \centering
  \includegraphics[width=\linewidth]{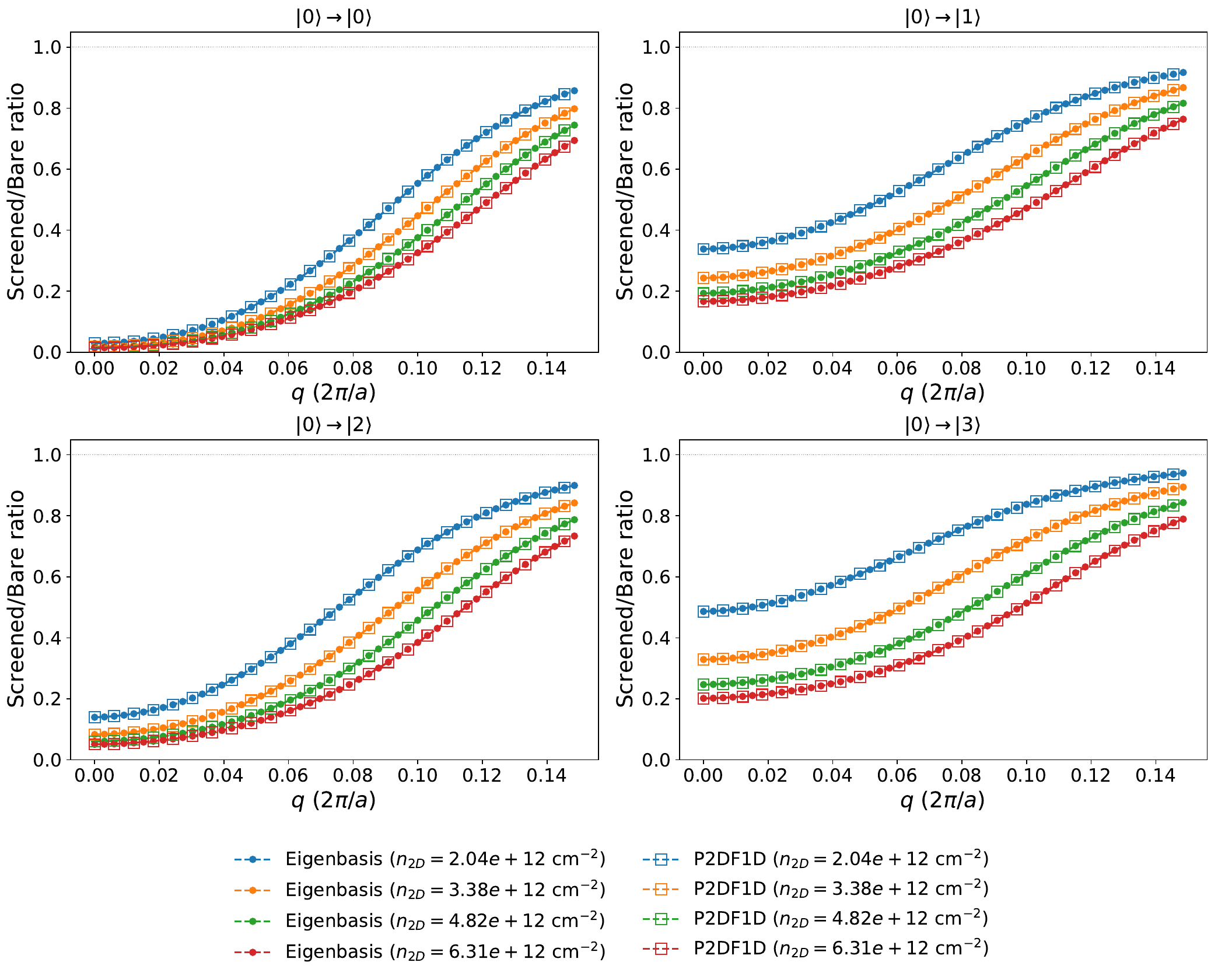}
  \caption{\label{fig:effectivescreening}%
    Screened-to-bare impurity-scattering matrix-element strength ratios versus
    longitudinal wavevector $q$ (in units of $2\pi/a$) computed using the
    direct P2DF1D and eigenbasis routes at the indicated sheet densities.
    The four panels show the intra- and intersubband transitions
    $|0\rangle\rightarrow|0\rangle$, $|0\rangle\rightarrow|1\rangle$,
    $|0\rangle\rightarrow|2\rangle$, and $|0\rangle\rightarrow|3\rangle$
    out of the lowest subband. For clarity, markers are shown at a subset of
    the computed $q$ points. Agreement between routes in
    these scattering inputs complements the mobility comparison in
    Fig.~\ref{fig:mobility}.}
\end{figure}

Figure~\ref{fig:effectivescreening} compares the direct P2DF1D and eigenbasis
  routes before the transport rates are integrated into the mobility. It plots
  the ratio of screened to bare impurity-scattering matrix-element strengths
  against longitudinal wavevector $q$, resolved by individual band
  transitions out of the lowest subband. The two routes
  closely track one another in all displayed transitions
  across the plotted densities. Thus the agreement in mobility is supported at
  the level of the screened scattering inputs, rather than only after the
  energy and density averaging inherent in transport.

\subsection{Benchmark}
\label{sec:benchmark}
For transparency into the compute machinery, we report performance
in two modes. In benchmark mode, the individual computational phases of the
two routes are timed under identical serial-$q$ conditions. In production mode,
complete end-to-end transport simulations are timed with the parallel
workflow.
We benchmark the costs of Coulomb-kernel and dielectric assembly as
the pair basis grows, and examine convergence with the number of retained
spatial modes. Table~\ref{tab:benchmark} reports the measured costs in two phases over
$N_s=\benchSubbandsMin$--$\benchSubbandsMax$ (from $N_p=144$ to
$N_p=\benchPairs$). Here $N_p\leq N_s^2$ is the retained pair count after
pruning pairs whose occupation differences are negligible across the sampled
$(k,q)$ grid. In Phase~I the $q$-dependent kernel factor is
built once per $q$. It can be reused across all frequencies ($\omega$) if dynamic screening is needed,
although this is not shown in the present benchmark. Phase~I is
executed serially over $q$ for both routes. In this phase the direct route forms the full pair-space Coulomb
matrix $\mV(q)\in\mathbb{C}^{N_p\times N_p}$ via $N_p$ Poisson solves, whereas the
eigenbasis route forms only the low-rank factor $\mU(q)\in\mathbb{C}^{N_p\times m}$
from the precomputed modal projection. In benchmark Phase~II, both routes
construct their inverse-dielectric representations serially over the $q$ grid
at one frequency ($\omega=0$). The direct route forms the full
$N_p\times N_p$ inverse via LU at each $q$, while the eigenbasis route forms
the $m\times m$ inverse needed for its Woodbury factors
[Eq.~\eqref{eq:woodbury}]. In production, by contrast, Phase~II distributes
independent $(q,\omega)$ tasks across threads for both routes.

\begin{table}[!htbp]
\caption{\label{tab:benchmark}%
  Per-phase wall-clock and peak-memory comparison of the direct P2DF1D and
  the eigenbasis decomposition followed by low-rank route over a sweep of screening subband counts $N_s$
  (with $m=\benchModes$ retained modes throughout). $N_p$ denotes the truncated pair basis size. Phase~I is
  the $q$ dependent Coulomb-kernel assembly for
  the direct P2D1D route and the one-time $\mathbf{D},\mathbf{C}$ projector build for the
  eigenbasis route. Phase~II is the dense
  LU inversion for the direct P2DF1D route and the low-rank
  Sherman--Morrison--Woodbury solve for the eigenbasis route. The last
  column is the process peak-RSS growth over the route's two phases.}
\small
\begin{ruledtabular}
\begin{tabular}{l c c c c c}
Route & $N_s$ & $N_p$ & Phase~I (s) & Phase~II (s) & Peak RSS (GB) \\
\hline
\multirow{4}{*}{Direct P2DF1D} & 12 & 144 & 15.5 & 1.2 & $<1$ \\
 & 24 & 512 & 132.9 & 33.2 & $<1$ \\
 & 48 & 1280 & 775.0 & 474.0 & 2.2 \\
 & 96 & 3887 & 7260.7 & 12992.9 & 20.8 \\
\hline
\multirow{4}{*}{Eigenbasis} & 12 & 144 & 35.9 & 0.7 & $<1$ \\
 & 24 & 512 & 36.3 & 1.7 & $<1$ \\
 & 48 & 1280 & 38.9 & 3.8 & $<1$ \\
 & 96 & 3887 & 42.4 & 11.1 & $<1$ \\
\end{tabular}

\end{ruledtabular}
\end{table}

The direct kernel build is faster at $N_s=12$, but the eigenbasis route becomes
advantageous as the pair basis expands. At $N_s=\benchSubbandsMax$, it achieves
approximately 170-fold and 1170-fold speedups in Phases~I and~II, respectively,
with substantially lower peak-memory growth. All simulations were done using
Intel Cascade-Lake CPUs.
An aggressively parallel direct P2DF1D solve implementation could process multiple $q$
values concurrently. It would retain a separate factorization and solver workspace
for each active $q$ while sharing each factorization across the $N_p$
pair-density right-hand sides via block solves. This could
reduce wall-clock time (albeit at the cost of concurrency factor and workspace memory),
but would not eliminate the per-$q$ factorizations, solves, or pair-space
projection work. Thus the Phase~I speed-up in Table~\ref{tab:benchmark} is
relative to the measured serial-$q$ implementation. The approximately 1170-fold Phase~II reduction
likewise measures serial-$q$ inverse construction, not the parallel production
workflow discussed later. A production direct route could instead factor $\eps$ and solve
$\eps\mS=\mB$ for the required bare columns without forming $\epsinv$. Also distributing each direct dense solve
across cores (not done in this work) with ScaLAPACK~\cite{Deslippe2012} (e.g., \texttt{PZGESV}) could
trade concurrency across $(q,\omega)$ tasks for parallelism within each solve
on the same hardware. Neither optimization removes the $\Order(N_p^3)$ work
of dense pair-space LU factorization. The eigenbasis route instead factors an
$m\times m$ system at $\Order(m^3)$ in addition to assembling its low-rank
factors with $m\ll N_p$. This reduction in total work is independent of the parallelism choice.
It comes from replacing the full pair-space system with the much
smaller mode-space system.

\begin{figure}[!htbp]
  \centering
  \IfFileExists{production_benchmark.pdf}{%
    \includegraphics[width=\linewidth]{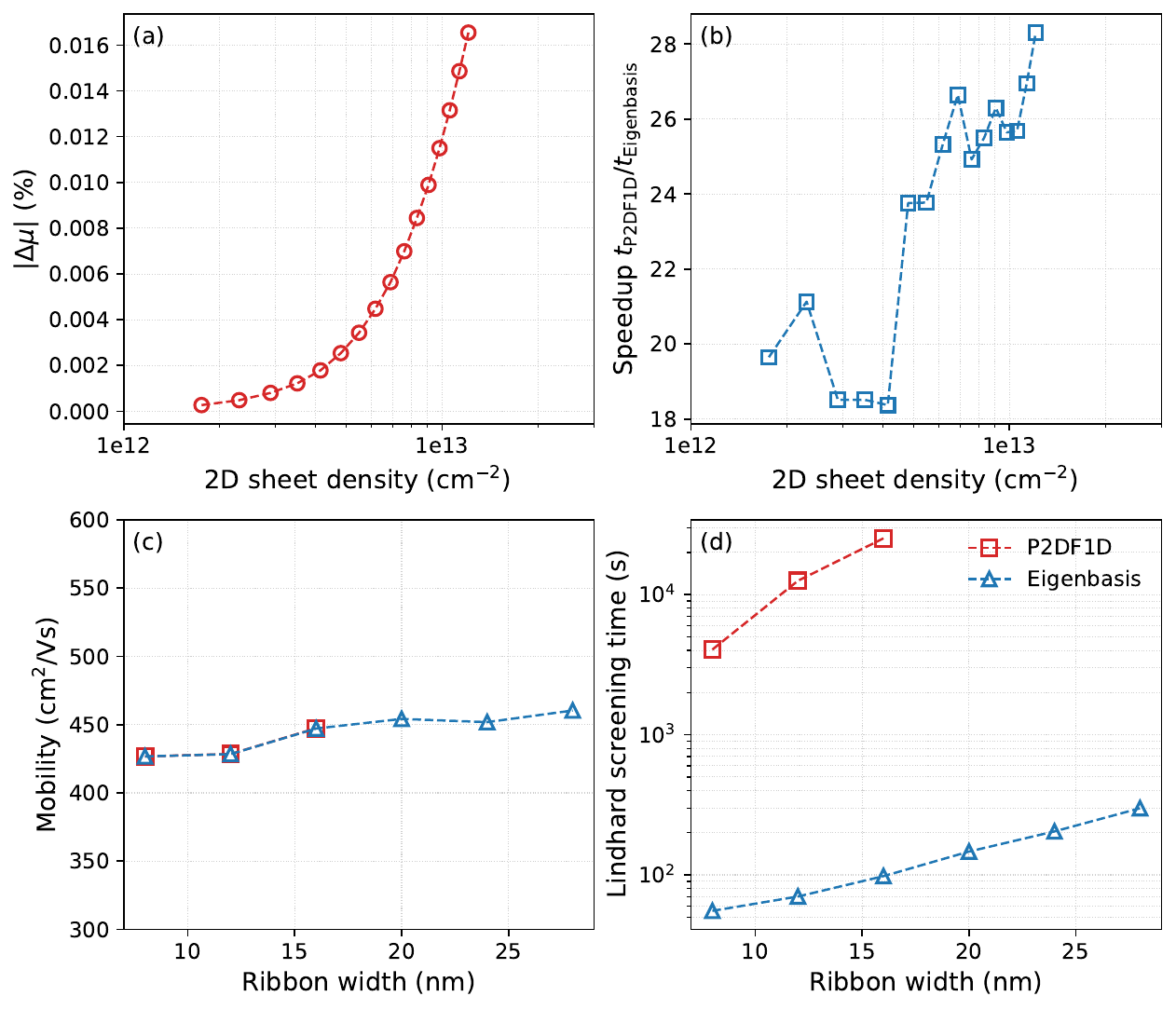}}{%
    \fbox{\parbox[c][3.2cm][c]{\linewidth}{\centering\footnotesize
      Run \texttt{make\_production\_figure.py} to generate
      \texttt{production\_benchmark.pdf}.}}}
  \caption{\label{fig:production-benchmark}%
    Paired production runs with direct P2DF1D and eigenbasis Lindhard
    screening. Within each pair the inputs differ only in the screening-route
    flag, and both routes use a 32-core reservation. (a)~Relative difference
    in net mobility,
    $|\Delta\mu|=100\,|\mu_{\rm eig}-\mu_{\rm dir}|/\mu_{\rm dir}$, between
    the routes plotted in Fig.~\ref{fig:mobility}, and (b)~speedup
    $t_{\rm P2DF1D}/t_{\rm Eigenbasis}$ in total simulation runtime, versus
    two-dimensional sheet density . (c)~Net mobility
    and (d)~total Lindhard screening time versus ribbon width at a fixed
    4~nm height. The screening time is the inclusive time of the complete
    Lindhard screening setup. Direct P2DF1D results are shown only up to
    16~nm. At this width the advantage of the eigenbasis route is already
    evident, and since the direct route's cost grows steeply with width, it
    was not run for wider ribbons.}
\end{figure}

Figure~\ref{fig:production-benchmark} shows that the eigenbasis advantage
persists in nanowire transport simulations in production mode with the same
physical and numerical inputs apart from the choice of Lindhard screening route. The paired runs
used Intel Cascade-Lake nodes with 32 cores and a reserved 320~GB of
memory per node. The net mobilities agree to within 0.02\% at every gate bias,
while total simulation runtime is 18--28 times lower with the eigenbasis route.
The eigenbasis runs also use about 3~GB of memory, compared with 39--67~GB for
the direct route. The relative mobility error increases systematically with
sheet density over the range studied. We attribute this to the contributions
of higher subbands at higher densities, whose pair densities can couple to
higher-order electrostatic modes. At any fixed modal basis size that is incomplete,
the relative mobility error (no matter how small) is expected to increase with increasing sheet density. Nevertheless, with
the present $m=100$ basis,
the maximum relative mobility error remains below 0.02\%.
This is negligible for practical transport calculations.

At fixed $N_s=150$, increasing $V_g$ brings more subband
pairs above the occupation-difference pruning threshold. The retained basis
grows from $N_p=3868$ to $5076$. The direct
route must solve and project more pair-density sources and invert a larger
$N_p\times N_p$ dielectric matrix, whereas the eigenbasis route retains
$m=100$ spatial modes. Its one-time setup accounts for only a
small fraction of the total simulation runtime. This setup includes the generalized
eigensolve, pair-source assembly, and modal projections. This growing pair-space cost explains the overall
increase in production speedup (seen in Figure~\ref{fig:production-benchmark}(b)) with sheet density. Unlike the serial-$q$ benchmark, both production
routes distribute $q$ tasks across threads. These end-to-end
times include the direct P2DF1D impurity Green-function solves used by both
routes as well as common transport work.

Figures~\ref{fig:production-benchmark}(c) and~(d) show how the two routes
scale with ribbon width at a fixed 4~nm height and $N_s=150$. The advantage
of the eigenbasis route becomes increasingly pronounced as the ribbon widens.
The growing pair basis makes direct source solves, projections, and dielectric
factorization progressively more expensive. In contrast, the eigenbasis route
compresses the screening response into a fixed set of $m=100$ electrostatic
modes. At a width of 16~nm, the complete Lindhard screening setup is about
257 times faster. This is a reduction of more than two orders of magnitude, while
the relative difference in net mobility remains below 0.05\% across all
completed direct comparisons. The eigenbasis calculations extend to wider
ribbons beyond those completed with the direct route. This combination of
accuracy and increasingly favorable scaling enables structure-aware screening
calculations for wide nanosheets~\cite{Dixit2025Nanosheet}, where the direct pair-space treatment
becomes a serious computational bottleneck.

\begin{figure}[!htbp]
  \centering
  \vspace{-0.5em}
  \IfFileExists{convergence_triptych.pdf}{%
    \includegraphics[width=\linewidth]{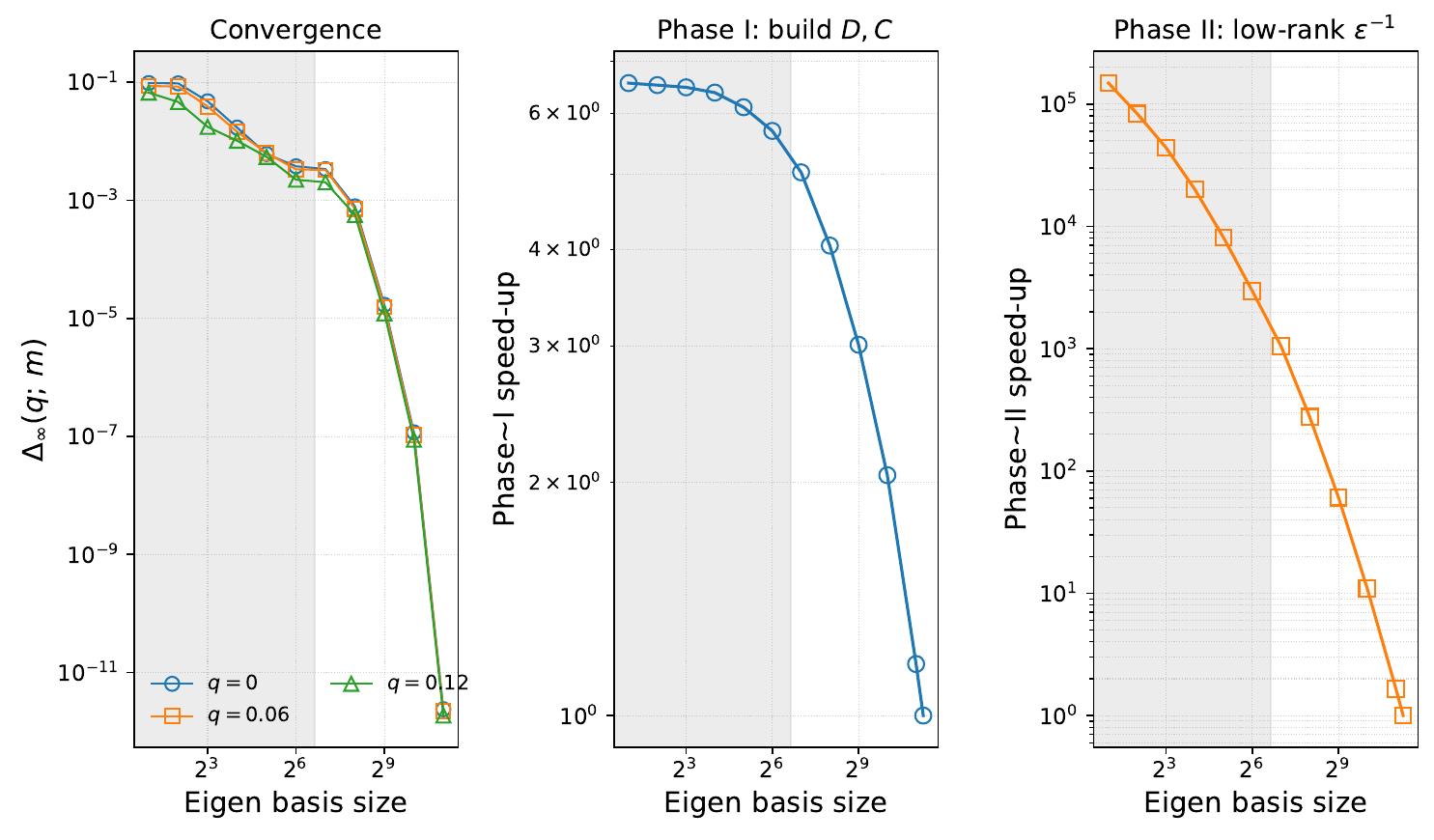}}{%
    \fbox{\parbox[c][3.2cm][c]{\linewidth}{\centering\footnotesize
      Run \texttt{make\_convergence\_artifacts.py} to generate
      \texttt{convergence\_triptych.pdf}.}}}
  \caption{\label{fig:convergence}%
    Systematic convergence of the eigenbasis route with the retained-mode count
    $m$, at a fixed pair basis ($N_s=\convSubbands$, $N_p=\convPairs$).
    Left: the per-$q$ truncation error
    $\Delta_\infty(q;m)\equiv\lVert\varepsilon^{-1}_m(q)-
    \varepsilon^{-1}_{N_{eq}}(q)\rVert_\infty$, the $L_\infty$ norm
    of the inverse-dielectric difference between the truncated basis of size
    $m$ and the full basis $m=N_{eq}=\convMmax$, which reproduces the direct
    P2DF1D route exactly. All bases are nested truncations of a single
    generalized eigendecomposition. Curves are shown for longitudinal
    wavevectors $q=0$, $0.06$, and $0.12$ (in units of $2\pi/a$). Center (right): the relative speed-up of
    Phase~I (Phase~II) as the basis is
    truncated, referenced to the full basis $m=\convMmax$ (speed-up $=1$).
    Phase~I includes the shared eigendecomposition, which bounds its
    speed-up at small $m$. Shading marks $m\leq100$ in all three panels.}
\end{figure}

Figure~\ref{fig:convergence} examines mode-count convergence at fixed
$N_s=\convSubbands$ and $N_p=\convPairs$. All basis sizes are nested
truncations of one generalized eigendecomposition, so $m$ is the only
variable. For the three $q$ values, the left
panel shows the largest absolute entry of the difference in
$\varepsilon^{-1}(q)$ between the truncated basis and the full basis
$m=\convMmax$. The identity
terms cancel, allowing this difference to be evaluated from the low-rank
factors without forming a dense $N_p\times N_p$ matrix. Because the full
eigenbasis recovers the direct P2DF1D route exactly, this measure is the
truncation error itself. Together with the
independent comparisons in Figs.~\ref{fig:mobility}
and~\ref{fig:effectivescreening}, it provides a practical
criterion for selecting $m$. The remaining panels show the cost of increasing
the basis.

\vspace{-0.5\baselineskip}
\section{Conclusion}
\label{sec:conclusion}
The central test of the eigenbasis route is whether its reduced representation
preserves the scattering physics that reaches a transport calculation. In the
gated Si nanoribbon studied here, the eigenbasis and direct P2DF1D routes give
closely agreeing screened-to-bare impurity-scattering strengths across wavevectors and densities, and indistinguishable screened mobilities. Varying the number
of retained modes provides a practical check on the stability of the computed
dielectric response. The eigenbasis route significantly reduces compute time in both the
serial-$q$ screening benchmark and the parallel end-to-end production runs.

These results establish an efficient route to structure-aware screening for
the gated nanowires. While the kernel construction is independent of the chosen
electronic-structure Hamiltonian, the
present result shows that resolving the device electrostatics and screening its
scattering matrix elements need not require a fresh transverse solve at every
wavevector, carrying out expensive double integrals to build Coulomb kernels, or assembling dense dielectric matrices.
Although this study considered static perturbations, the formalism extends
naturally to time-dependent ones. The modal projectors and the Coulomb kernel
are frequency independent. Only the polarizability $\chio(q,\omega)$ changes with $\omega$,
and with it the small $m\times m$ Woodbury system.

\raggedbottom
\section*{Acknowledgement}
The authors thank Elena Morozova and Vladimir Degtyarov for their development work on the
SP2D and LBTE solvers. The authors acknowledge the use of Claude Opus and GPT-6 Sol AI models for portions of the code generation and manuscript preparation. The authors themselves conceived the idea and carried out the mathematical formulations, simulation set ups, and scientific interpretation of results. The authors hold responsibility for the manuscript in its entirety. All calculations were done on Intel's in-house compute clusters.

\appendix

\section{SCREENING WITH $k$-DEPENDENT HAMILTONIANS}
\label{app:kdep}
The pair-basis formalism of Secs.~\ref{sec:background}--\ref{sec:modal} rests on
one assumption. The transverse envelopes $\psi_i(\rperp)$ do not depend on the
longitudinal wavevector $k$. The pair density~\eqref{eq:pairdensity} is then the
same for every $k$, and the $k$ integral in Eq.~\eqref{eq:chi0} can be carried
out before the Coulomb projection, leaving one polarizability per
subband pair. For $k$-dependent Hamiltonians this assumption fails, but the formalism described in this paper still applies. In this Appendix, we use a multiband $\mathbf{k}\!\cdot\!\mathbf{p}$ Hamiltonian for the valence-band manifold as an example. The approach generalizes to any model or \textit{ab initio} Hamiltonian. The envelopes
$\psi_{i,k}(\rperp)=\{\psi_{i,k,s}(\rperp)\}_{s}$ are complex multicomponent
spinors (components $s$) whose shape changes with $k$.

\subsection{Transition basis and the per-$k$ polarizability}
\label{app:kdep-chi}
The basic object is no longer a subband pair $(i,j)$ but a transition
\begin{equation}
  t = (i,k;\,j,k{+}q),
  \label{eq:transition}
\end{equation}
from band $i$ at $k$ to band $j$ at $k+q$. We refer to this as transition basis. Its transition density, contracted
over the spinor components at each transverse point, is
\begin{equation}
  \rho_t(\rperp) = \sum_{s}\psi^{*}_{i,k,s}(\rperp)\,\psi_{j,k+q,s}(\rperp),
  \label{eq:transdensity}
\end{equation}
which replaces $n_p$ of Eq.~\eqref{eq:pairdensity}. Because $\rho_t$ carries its
own $k$ dependence, the $k$ integral of Eq.~\eqref{eq:chi0} can no longer be
pulled through the Coulomb projection. The non-interacting Lindhard bubble is therefore kept
resolved in $k$ with each $k$ sample contributing its own diagonal element.
For the static perturbations considered here ($\omega=0$),
\begin{equation}
  \chi_t^{0}(q)
  = \frac{\Delta k}{2\pi}\;
    \frac{f\big(E_i(k)\big)-f\big(E_j(k{+}q)\big)}
         {E_i(k)-E_j(k{+}q)},
  \label{eq:chitrans}
\end{equation}
where $\Delta k$ is the quadrature weight of the $k$ sample (the local sample
spacing).

\begin{figure}
  \centering
  \begin{tikzpicture}[baseline]
    \coordinate (L1) at (0,0);
    \coordinate (R1) at (1.8,0);
    \draw[coulombline] (-0.8,0) -- (L1);
    \draw[coulombline] (R1) -- (2.6,0);
    \draw[fermionline] (L1) to[out=70,in=110] (R1);
    \draw[fermionline] (R1) to[out=-110,in=-70] (L1);
    \fill (L1) circle (1.3pt);
    \fill (R1) circle (1.3pt);
    \node[above] at (0.9,0.34) {\footnotesize $E_j(k{+}q)$};
    \node[below] at (0.9,-0.34) {\footnotesize $E_i(k)$};
    \node at (0.9,-1.15) {$\chi^0_{(i,j)}=\displaystyle\int\!dk\,(\cdots)$};
    \node at (3.35,0) {$\longrightarrow$};
    \coordinate (L2) at (4.9,0);
    \coordinate (R2) at (6.7,0);
    \draw[coulombline] (4.1,0) -- (L2);
    \draw[coulombline] (R2) -- (7.5,0);
    \draw[fermionline] (L2) to[out=70,in=110] (R2);
    \draw[fermionline] (R2) to[out=-110,in=-70] (L2);
    \fill (L2) circle (1.3pt);
    \fill (R2) circle (1.3pt);
    \node[above] at (5.8,0.34) {\footnotesize $\psi_{j,k+q},\,E_j(k{+}q)$};
    \node[below] at (5.8,-0.34) {\footnotesize $\psi_{i,k},\,E_i(k)$};
    \node at (5.8,-1.15) {$\chi_t^{0},\ \ t=(i,k;\,j,k{+}q)$};
  \end{tikzpicture}
  \caption{\label{fig:perkbubble}%
    Left: with $k$-independent envelopes the polarizability bubble is integrated over $k$,
    giving one polarizability per subband pair. Right: with $k$-dependent
    envelopes the vertices carry $k$-dependent transition densities
    [Eq.~\eqref{eq:transdensity}], so the bubble is kept resolved in $k$ and each
    $k$ sample is a separate element $\chi_t^{0}$ of a diagonal polarizability
    [Eq.~\eqref{eq:chitrans}].}
\end{figure}
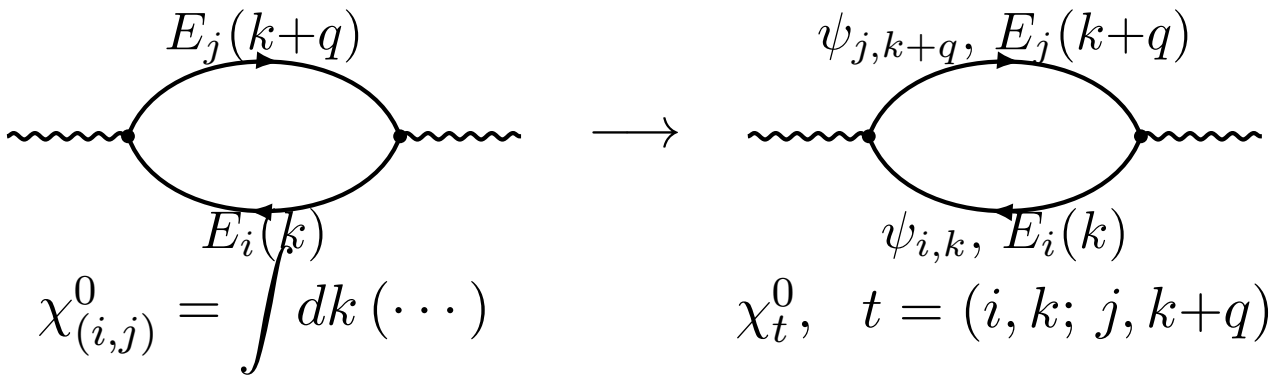

When the envelopes are $k$-independent, $\rho_t=n_{(i,j)}$ for every $k$ and
summing Eq.~\eqref{eq:chitrans} over $k$ recovers the pair polarizability,
\begin{equation}
  \sum_{k}\chi^{0}_{(i,k;\,j,k+q)}(q) = \chi^{0}_{(i,j)}(q,\omega{=}0),
  \label{eq:chireduce}
\end{equation}
so the transition basis contains the pair basis as the special case in which all
$k$ slices of a pair share one density (Fig.~\ref{fig:perkbubble}). With this transition basis,
the basis size grows from $N_s^{2}$ to $N_t\lesssim N_s^{2}N_k$ per $q$.
Here $N_k$ is the number of $k$ samples.

\subsection{Induced charge from first-order perturbation theory}
\label{app:kdep-poisson}
The carriers respond to the total perturbing potential $\vphi$, which includes
both the impurity field and the induced carrier response. The impurity alone
generates the bare potential $\vphi_{\mathrm{bare}}$ of Eq.~\eqref{eq:bareimp}. The net (screened) perturbative $\phi(\rperp)\,e^{iqz}$
couples a state $(i,k)$ to
$(j,k{+}q)$.
The matrix element for such coupling is
\begin{equation}
  \beta_t = \langle j,k{+}q|\phi|i,k\rangle
          = \sum_a A_a\,\rho_t^{*}(a)\,\phi(a) ,
  \label{eq:betat}
\end{equation}
where $\rho_t^{*}=\sum_s\psi_{i,k,s}\psi^{*}_{j,k+q,s}$ by
Eq.~\eqref{eq:transdensity}. First-order perturbation theory mixes each state
of the pair with the other,
\begin{subequations}
  \label{eq:admixture}
  \begin{align}
    |i,k\rangle^{(1)} &= |i,k\rangle
      + \frac{\beta_t}{E_i(k)-E_j(k{+}q)}\,|j,k{+}q\rangle ,
      \label{eq:admixture-i}\\
    |j,k{+}q\rangle^{(1)} &= |j,k{+}q\rangle
      + \frac{\beta_t^{*}}{E_j(k{+}q)-E_i(k)}\,|i,k\rangle ,
      \label{eq:admixture-j}
  \end{align}
\end{subequations}
where the second coupling comes from the conjugate component
$\phi^{*}e^{-iqz}$. The density of each perturbed state gains a cross term
proportional to $\psi^{*}_{i,k}\psi_{j,k+q}$, i.e.\ to $\rho_t$.
This term varies as $e^{iqz}$. From Eq.~\eqref{eq:admixture-i} this term is
$\beta_t\rho_t/[E_i(k)-E_j(k{+}q)]$, weighted by the occupation $f(E_i(k))$.
From Eq.~\eqref{eq:admixture-j} it has the same magnitude and the opposite
sign, weighted by $f(E_j(k{+}q))$. Adding the two leaves the occupation
difference in the numerator, which is exactly $\chi_t^{0}$ of
Eq.~\eqref{eq:chitrans} once the prefactor $\Delta k/2\pi$ is
included. Summing the occupation-weighted densities of the first-order states
over all bands $n$ and $k$ samples therefore gives the induced charge
\begin{equation}
  \begin{split}
  \rho_{\mathrm{ind}}(\rperp)
  &= \sum_{n,k} \frac{\Delta k}{2\pi}\,f\big(E_n(k)\big)
     \Big[\big|\langle\mathbf{r}|n,k\rangle^{(1)}\big|^{2}\Big]_{q}\\
  &= \sum_t \frac{\Delta k}{2\pi}\,
     \frac{f\big(E_i(k)\big)-f\big(E_j(k{+}q)\big)}{E_i(k)-E_j(k{+}q)}\,
     \beta_t\,\rho_t(\rperp)
  = \sum_t \chi_t^{0}\,\beta_t\,\rho_t(\rperp),
  \end{split}
  \label{eq:rhoind}
\end{equation}
where $[\cdot]_{q}$ keeps the part of the density that varies as $e^{iqz}$
and is linear in $\phi$, and $|\cdot|^{2}$ includes the sum over spinor
components $s$. The unperturbed densities have no $e^{iqz}$ component, so only
the cross terms of Eqs.~\eqref{eq:admixture-i} and~\eqref{eq:admixture-j}
contribute.
Each transition responds with amplitude $\chi_t^{0}\beta_t$, and the spatial shape
of its response is its own transition density. The response is diagonal in $t$
because the carriers are independent at the level of $\chi_t^{0}$. Transitions
couple to one another only through the Coulomb interaction. Crucially,
$\beta_t$ is the matrix element of the total potential $\vphi$, not the
bare one. The carrier response is driven by the total self-consistent potential, comprising the bare perturbation and the induced potential.

\subsection{Spectral expansion of the induced potential}
\label{app:kdep-mode}
Here we use the induced charge to compute the induced potential. The $\vb$ vectors are used as finite-volume loads of charge-density samples.
To clarify, $(\vb_t)_a=A_a\,\rho_t(a)$ and
$(\vb_{\mathrm{ind}})_a=A_a\,\rho_{\mathrm{ind}}(a)$.
Both $\vb_t$ and $\vb_{\mathrm{ind}}$ have length $N_{\mathrm{eq}}$,
the number of mesh potential degrees of freedom.
Equation~\eqref{eq:rhoind} therefore gives the induced load
\begin{equation}
  \vb_{\mathrm{ind}}=\sum_t\chi_t^{0}\,\beta_t\,\vb_t.
  \label{eq:inducedload}
\end{equation}
We collect the transition loads as the columns of
$\mathcal{B}=[\vb_1,\ldots,\vb_{N_t}]$.
First we retain the complete set of real generalized eigenvectors
$\mX^{(\phi)}=[\vv_1,\dots,\vv_{N_{\mathrm{eq}}}]$ of Sec.~\ref{sec:eigenbasis} and
define the modal projector
\[
  \mC^{(\phi)}=\mX^{(\phi)\top}\mathcal{B}.
\]
The superscript $(\phi)$ identifies quantities in the mesh-potential formulation.
Because the generalized eigenvectors are real, the reverse projection is its
Hermitian adjoint $\mC^{(\phi)\dagger}=\mathcal{B}^\dagger\mX^{(\phi)}$, even when the
transition densities are complex. The modal coefficients of the bare and
total potentials are
\begin{equation}
  \bm{\gamma} = \mX^{(\phi)\top}\mM\,\vphi_{\mathrm{bare}},
  \qquad
  \bm{\gamma}_s = \mX^{(\phi)\top}\mM\,\vphi .
  \label{eq:gammadef}
\end{equation}
Since we have not truncated the basis yet, the completeness relation $\mX^{(\phi)}\mX^{(\phi)\top}\mM=\mI$ holds and we can write $\vphi=\mX^{(\phi)}\bm{\gamma}_s$. To that end, the following three steps lead us to the spectral form of the induced potential.

\begin{enumerate}
  \item Inserting
        $\vphi=\mX^{(\phi)}\bm{\gamma}_s$ into Eq.~\eqref{eq:betat},
        \begin{equation}
          \bm{\beta} = \mC^{(\phi)\dagger}\bm{\gamma}_s.
          \label{eq:betafromgamma}
        \end{equation}
  \item Because
        $\mX^{(\phi)\top}\mA(q)\mX^{(\phi)}=\operatorname{diag}(\lambda_\nu+q^{2})$
        [Eqs.~\eqref{eq:opsplit} and~\eqref{eq:geneig}], the induced Poisson solve is
        \begin{equation}
          \bm{\gamma}_{\mathrm{ind}} = \bLam^{(\phi)}(q)\,\mX^{(\phi)\top}\vb_{\mathrm{ind}} .
          \label{eq:inducedpoissonmodal}
        \end{equation}
        Here $\bLam^{(\phi)}(q)=\operatorname{diag}\big(1/(\lambda_\nu+q^{2})\big)$ as in
        Eq.~\eqref{eq:Vmatrix}. The source term still requires the induced load
        projected onto the modes.
    \item Applying $\mX^{(\phi)\top}$ to
      Eq.~\eqref{eq:inducedload} and using the same projector gives
        \begin{equation}
          \mX^{(\phi)\top}\vb_{\mathrm{ind}}
          = \sum_t \chi_t^{0}\,\beta_t\,\mX^{(\phi)\top}\vb_t
          = \mC^{(\phi)}\,\chio\,\mC^{(\phi)\dagger}\bm{\gamma}_s,
          \qquad \chio=\operatorname{diag}(\chi_t^{0}).
          \label{eq:Pmode}
        \end{equation}
        The $N_{\mathrm{eq}}\times N_{\mathrm{eq}}$ product
        $\mC^{(\phi)}\chio\mC^{(\phi)\dagger}$ is the polarizability in the complete
        modal basis. Its contraction over transitions
        contains the entire sum over bands and $k$.
        Substituting Eq.~\eqref{eq:Pmode} into the modal Poisson solve,
        Eq.~\eqref{eq:inducedpoissonmodal}, gives
        \begin{equation}
          \bm{\gamma}_{\mathrm{ind}} = \bLam^{(\phi)}(q)\,\mC^{(\phi)}\,\chio\,\mC^{(\phi)\dagger}\bm{\gamma}_s .
          \label{eq:deltagamma}
        \end{equation}
\end{enumerate}

\subsection{Self-consistency with RPA}
\label{app:kdep-push}
Adding the bare coordinates to Eq.~\eqref{eq:deltagamma} and solving for the
total modal coordinates gives
\begin{equation}
  \bm{\gamma}_s = \big(\mI-\bLam^{(\phi)}\mC^{(\phi)}\chio\mC^{(\phi)\dagger}\big)^{-1}\bm{\gamma} .
  \label{eq:gammaself}
\end{equation}
The matrix $\eps_{\mathrm{mode}}=\mI-\bLam^{(\phi)}\mC^{(\phi)}\chio\mC^{(\phi)\dagger}$ is the
mode-space dielectric operator. At this stage it has size
$N_{\mathrm{eq}}\times N_{\mathrm{eq}}$ because no modes have been discarded.
Read iteratively, the bare potential induces a charge whose modal potential is
$\bLam^{(\phi)}\mC^{(\phi)}\chio\mC^{(\phi)\dagger}\bm{\gamma}$. That potential induces more charge
with modal potential $(\bLam^{(\phi)}\mC^{(\phi)}\chio\mC^{(\phi)\dagger})^2\bm{\gamma}$, and the process repeats.
The inverse gives the self-consistent RPA response. In the complete basis,
reconstructing the total potential from Eq.~\eqref{eq:gammaself} gives
\begin{equation}
    \vphi = \mX^{(\phi)}\,\big(\mI-\bLam^{(\phi)}\mC^{(\phi)}\chio\mC^{(\phi)\dagger}\big)^{-1}
      \mX^{(\phi)\top}\mM\,\vphi_{\mathrm{bare}} .
  \label{eq:phimodal}
\end{equation}
Using the push-through identity~\cite{PushThroughIdentity,HendersonSearle1981}
and completeness, we separate the bare potential from the induced correction. Moreover,
$\mC^{(\phi)\dagger}\mX^{(\phi)\top}\mM=\mathcal{B}^\dagger$ by completeness.
The mesh-space factors therefore simplify to
\[
  \begin{aligned}
    \mU^{(\phi)} &= \mX^{(\phi)}\bLam^{(\phi)}
      \in\mathbb{C}^{N_{\mathrm{eq}}\times N_{\mathrm{eq}}},\\
    \mY^{(\phi)} &= \mC^{(\phi)}\chio\mathcal{B}^\dagger
      \in\mathbb{C}^{N_{\mathrm{eq}}\times N_{\mathrm{eq}}}.
  \end{aligned}
\]
The bare-to-screened relation becomes
\begin{equation}
  \vphi = \vphi_{\mathrm{bare}}
    + \mU^{(\phi)}\,\big(\mI-\mY^{(\phi)}\mU^{(\phi)}\big)^{-1}
      \big(\mY^{(\phi)}\vphi_{\mathrm{bare}}\big).
  \label{eq:phiscreened}
\end{equation}
This has the same bare-plus-correction structure as Eq.~\eqref{eq:woodbury}.
The superscript $(\phi)$ distinguishes the mesh-space factors from the pair-space
$\mU$ and $\mY$ of the main text. Unlike in the main text, where we screen matrix
elements, here we screen the mesh potential directly. The screened potential
can then be reused for different matrix elements, without retaining
screened amplitudes for every transition. After truncation, the explicit
mesh-space factors can require less storage when the mesh is smaller than the
$k$-resolved transition basis ($N_{eq}<N_t$), although transition sums are still needed to
construct the response.

Now we truncate the basis to $m$ modes in $\mX_m^{(\phi)}$ and the corresponding diagonal entries
of $\bLam_m^{(\phi)}$. Define $\mC_m^{(\phi)}=\mX_m^{(\phi)\top}\mathcal{B}$ and the reduced factors
\[
  \begin{aligned}
    \mU_m^{(\phi)} &= \mX_m^{(\phi)}\bLam_m^{(\phi)}
      \in\mathbb{C}^{N_{\mathrm{eq}}\times m},\\
    \mY_m^{(\phi)} &= \mC_m^{(\phi)}\chio\mathcal{B}^\dagger
      \in\mathbb{C}^{m\times N_{\mathrm{eq}}}.
  \end{aligned}
\]
The transition overlaps of the bare potential remain
$\bm{\beta}_{\mathrm{bare}}=\mathcal{B}^\dagger\vphi_{\mathrm{bare}}$ at full
mesh resolution. Solving the reduced self-consistency problem gives the approximation
\begin{equation}
  \boxed{\;
  \vphi^{(m)}=\vphi_{\mathrm{bare}}
    +\mU_m^{(\phi)}\big(\mI-\mY_m^{(\phi)}\mU_m^{(\phi)}\big)^{-1}
      \big(\mY_m^{(\phi)}\vphi_{\mathrm{bare}}\big).
  \;}
  \label{eq:phitruncated}
\end{equation}
Here $\mY_m^{(\phi)}\mU_m^{(\phi)}$ is $m\times m$.
The reduced matrix is formed and factorized after truncation, rather than
extracted from the inverse of the full matrix. The bare potential and its
transition overlaps are not projected onto the retained modes and they retain their full mesh resolution.
Only the induced potential is restricted to the low-rank span of modes.

\subsection{Benchmark on transport}
\label{app:kdep-benchmark}

We consider a nanoribbon of $3\,\mathrm{nm}\times6\,\mathrm{nm}$
cross-section with an interface charged-impurity density of
$10^{12}\,\mathrm{cm}^{-2}$ and calculate hole mobility limited by channel
phonons and the interface-impurity scattering screened by the Lindhard response.
The calculations follow the same self-consistent SP2D-to-LBTE framework as
the main text, summarized in the flowchart of Fig.~\ref{fig:simflow}.

\begin{figure*}[!htbp]
  \centering
  \IfFileExists{holes_benchmark.pdf}{%
    \includegraphics[width=0.92\linewidth,height=0.78\textheight,keepaspectratio]{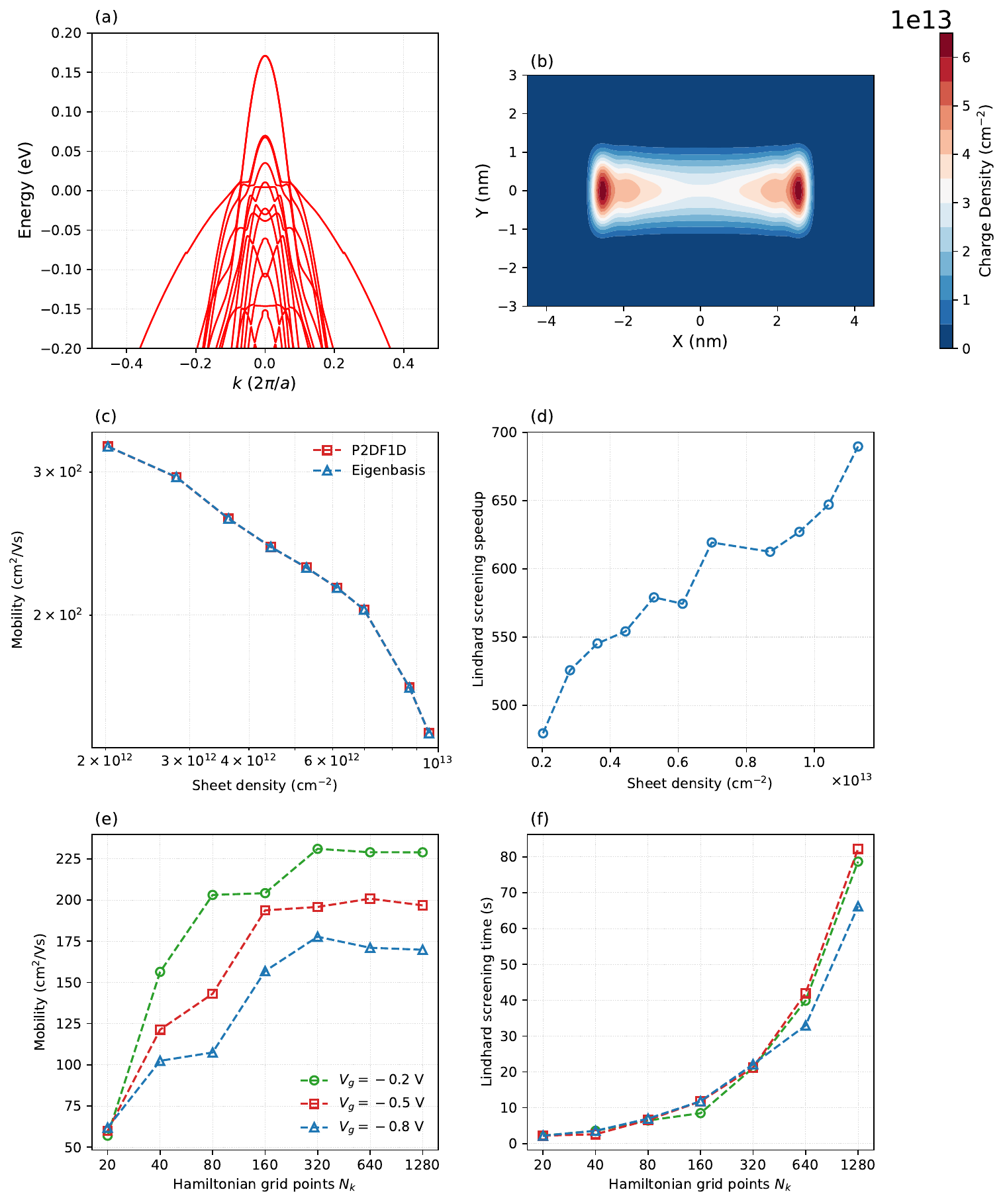}}{%
    \fbox{\parbox{0.9\linewidth}{Run
      \texttt{python make\_holes\_figure.py} to generate
      \texttt{holes\_benchmark.pdf}.}}}
  \caption{\label{fig:holesbenchmark}%
    Hole transport with Lindhard screening using 6-band
    $\mathbf{k}\!\cdot\!\mathbf{p}$ Hamiltonian.
    (a) Bandstructure and (b) self-consistent hole density.
    (c) Mobility versus sheet density for the direct P2DF1D and eigenbasis
    routes at $N_k=80$. (d) Speed up in Lindhard screening operator set up
    by using eigenbasis route compared to direct P2DF1D route.
    (e) Convergence of mobility versus Hamiltonian grid size and
    (f) Lindhard screening time for the eigenbasis route at
    $V_g=-0.2$, $-0.5$, and $-0.8$ V, with matching curve styles in the
    bottom panels.}
\end{figure*}

Figure~\ref{fig:holesbenchmark} applies the $k$-resolved formulation to
hole transport with a 6-band $\mathbf{k}\!\cdot\!\mathbf{p}$ Hamiltonian. The
bandstructure and self-consistent hole density are shown in panels (a) and
(b). At a common Hamiltonian $k$-grid of $N_k=80$, panels (c) and (d) compare
the P2DF1D and eigenbasis mobilities and the speedup in Lindhard
screening kernel build time using eigen basis route over the P2DF1D route. The close agreement of the mobilities
tests the screening routes at the same $k$-discretization.

Panels (e) and (f) addresses convergence of mobility by increasing $N_k$
from 20 to 1280 at three fixed gate biases. The mobility remains sensitive
to grid refinement well beyond the coarse grids, showing why dense
sampling is needed for the multiband hole calculation. In contrast, the
eigenbasis screening calculation retains a modest cost as the grid is
refined. The timing shown is the Lindhard screening operator time,
including its nested operations, rather than the total simulation time.
Thus, the eigenbasis route makes structure-aware screening practical on
the dense Hamiltonian grids needed to approach converged hole mobility.
The bottom-row curves are compared at fixed gate bias, not fixed sheet
density, since the self-consistent density also depends on the $k$-grid for a given gate bias.

\begin{thebibliography}{99}
\bibitem{PushThroughIdentity}
The push-through identity used here is
\[
  \begin{aligned}
    &\big(\mI-\bLam^{(\phi)}\mC^{(\phi)}\chio\mC^{(\phi)\dagger}\big)^{-1}\\
    &\quad=\mI+\bLam^{(\phi)}\big(\mI-\mC^{(\phi)}\chio\mC^{(\phi)\dagger}\bLam^{(\phi)}\big)^{-1}\mC^{(\phi)}\chio\mC^{(\phi)\dagger} ,
  \end{aligned}
\]
provided the indicated inverses exist.
\end{thebibliography}
\end{document}